%% file: paper_v7.tex
\pdfoutput=1
\documentclass[11pt]{article}

\usepackage[a4paper,margin=2.4cm]{geometry}
\usepackage[T1]{fontenc}
\usepackage{lmodern}
\usepackage{microtype}
\usepackage{amsmath,amssymb,amsthm}
\usepackage{booktabs}
\usepackage{array}
\usepackage{longtable}
\usepackage{graphicx}
\usepackage{xcolor}
\usepackage{enumitem}
\usepackage{pifont}
\usepackage[numbers,sort&compress]{natbib}
\usepackage[colorlinks=true,linkcolor=blue!50!black,citecolor=blue!50!black,urlcolor=blue!50!black]{hyperref}

\newtheorem{proposition}{Proposition}
\newtheorem{corollary}{Corollary}
\setlist{nosep,leftmargin=*}
\input{tables/testbed_numbers.tex}
\input{tables/sim_numbers.tex}
\input{tables/ident_numbers.tex}
\input{tables/calibration_numbers.tex}
\input{tables/checker_numbers.tex}
\input{tables/agents_numbers.tex}

\title{How Many Agents Does a Usability Study Need?}

\author{Swaroop Panda\\\small\texttt{Northumbria University}}
\date{}

\begin{document}
\maketitle

\begin{abstract}\noindent
LLM agents are increasingly run again and again to \emph{find} things: usability problems, bugs, vulnerabilities, failure modes. How many runs are enough is then read off a discovery curve, as with the classic ``five users'' rule of usability testing. We show that such curves cannot be trusted unless some problems are known in advance, using agent-based usability testing as the worked case. First, we prove that the share $c$ of problems a panel can ever find is not identifiable from the problems it does find. Every completeness estimate built from found problems that is correct when all problems are findable therefore suffers an \emph{invisible-ceiling bias} of $(1-c)\pi_m$, where $\pi_m$ is the chance that a findable problem has been found after $m$ runs. Second, in simulation the classic model $1-(1-p)^n$ promises 90\% coverage after \simval{S3@n90m1} sessions when only 75\% of problems are findable, and, when problems differ in difficulty, says \simval{S2@n90m1} sessions suffice where \simval{S2@n90true} are needed. Third, planted defects make $c$ measurable, but at a price: with 60 moderately detectable defects and 40 sessions its error is about \calval{75@moderate@60@40@rmse}, an error of 0.05 needs about 240, and defects that are rarely found barely help. Fourth, we introduce \emph{PlantedUX}, four websites with \tbval{defects} planted, browser-verified defects, and show that an automated accessibility checker finds only \ckval{on} of them, none of the \ckval{sev3} most severe. Fifth, we run \agval{nsessions} LLM-agent sessions on PlantedUX (four open-weight models): a 40-session panel with one small model found \agval{p1found} of the \tbval{defects} defects, yet the classic stopping-rule estimates declared the same panel 95--99\% complete while the planted defects show the truth to be \agval{truth10} after ten sessions per site. Panel comparisons at this scale were far from significant, as our power analysis predicts.
\end{abstract}

\section{Introduction}

``How many users do we need?'' is one of the oldest questions in usability evaluation. Early work modelled the share of problems found by $n$ independent participants as $1-(1-p)^n$ \citep{virzi1992refining,nielsen1993mathematical}, which led to the advice that about five users find most problems. Later work showed that the estimate depends heavily on the sample \citep{faulkner2003beyond}, that $p$ estimated from small samples is too high \citep{lewis2001evaluation}, that evaluators differ widely in what they find \citep{hertzum2001evaluator}, and that treating all problems as equally easy to find is unsafe \citep{schmettow2012sample}.

LLM agents can now operate a browser, attempt tasks and write up the problems they meet \citep{zhou2024webarena,lu2025uxagent}. Because agent sessions are cheap, the old question becomes pressing in a new way: does adding sessions keep finding new problems, or do agents that share a model and a prompt keep finding the same ones? The natural instrument is the discovery curve. This paper is about whether that instrument works, and what it needs.

\begin{figure}[t]
\centering
\begin{minipage}[c]{0.56\linewidth}
\includegraphics[width=\linewidth]{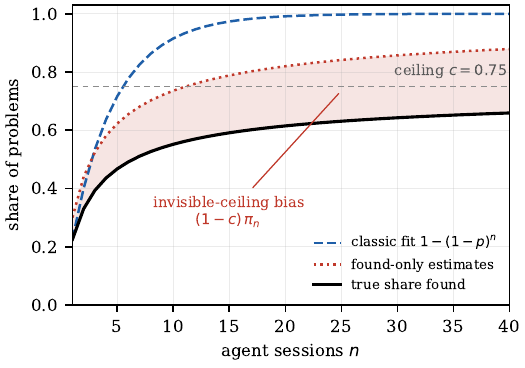}
\end{minipage}\hfill
\begin{minipage}[c]{0.41\linewidth}
\small
\fbox{\parbox{0.95\linewidth}{\textbf{Takeaways for anyone counting what agents find}\\[0.3em]
\textbf{1.} Do not extrapolate $1-(1-p)^n$. It ignores problems no run can reach.\\[0.2em]
\textbf{2.} Completeness estimated from found problems is an upper bound: even an estimate that is right when every problem is findable overshoots by the \emph{invisible-ceiling bias} $(1-c)\pi_m$. On our agent data found-only estimates claimed 99\% where the truth was 25\%.\\[0.2em]
\textbf{3.} Measure the ceiling $c$ with planted problems: with 40 runs, 60 moderately findable ones give an error of about \calval{75@moderate@60@40@rmse}; 0.05 needs about 240.\\[0.2em]
\textbf{4.} Compare panels problem by problem (paired test), not by fitted curves --- and expect low power at practical scale.}}
\end{minipage}
\caption{The invisible-ceiling bias when a quarter of problems are out of reach ($c=0.75$; scenario S3 of Section~\ref{sec:sim}). Every completeness estimate built from found problems converges to the dotted curve, not to the truth; the classic model fitted to \simval{K} problems (dashed) promises full coverage.}
\label{fig:teaser}
\end{figure}

Our answer is that it needs problems known in advance. Agents can share blind spots: some problems may be out of reach for a panel however large it grows. A discovery curve built from the problems a panel found cannot see such a ceiling, and the human-study tools built on it then overstate how complete a study is (Figure~\ref{fig:teaser}). We make this precise, measure its size, and then exhibit it on real agent data.

The question is not specific to usability. Whenever an LLM agent is run repeatedly to find things (software bugs, security vulnerabilities, inputs that break a system, harmful behaviours of another model, or issues flagged by a panel of LLM judges \citep{jung2026logarithmic}), the same two questions arise: how many runs are enough, and how much is still missing? Our results depend only on which runs found which problems, not on what a problem is, so they apply to all of these settings. We use usability testing as the worked case because it has a long literature on discovery curves and because planted problems are easy to build and verify there.

\paragraph{Findings.}
\begin{enumerate}
  \item \textbf{The invisible-ceiling bias} (Section~\ref{sec:ident}). We prove that the findable share $c$ is not identifiable from found problems, so that any completeness estimate that is consistent when $c=1$ overstates completeness by $(1-c)\pi_m$. Simulation with \idval{bigK} problems matches the prediction.
  \item \textbf{The classic model misleads in both directions that matter} (Section~\ref{sec:sim}). It understates the sessions needed when problems differ in difficulty and promises coverage that cannot be reached when a ceiling exists. A heterogeneous model with a ceiling, chosen by AIC, recovers the truth.
  \item \textbf{Measuring a ceiling has a price} (Section~\ref{sec:design}). We give the error of the estimated ceiling as a function of the number of planted defects and sessions, and the power of panel comparisons.
  \item \textbf{PlantedUX, and what checkers miss} (Section~\ref{sec:testbed}). Four self-hosted websites with \tbval{defects} planted defects, each verified present when seeded and absent when clean, specified in enough detail to be rebuilt (Appendices~\ref{app:defects}--\ref{app:verify}). An automated checker, run on every page and on the exact state in which each defect shows, finds \ckval{on} of \ckval{n}.
  \item \textbf{Real agent sessions show the overstatement} (Section~\ref{sec:agents}). In \agval{nsessions} sessions by four open-weight models on PlantedUX, the best single-model panel found \agval{p1found} of \tbval{defects} defects in 40 sessions, yet the classic stopping-rule estimate declared it 95--99\% complete after as few as three sessions per site; a persona-diverse panel found more (\agval{p3found}) but the difference is not significant at this scale, exactly as the power analysis of Section~\ref{sec:design} predicts. False reports were rare: 86\% of \agval{reports} reports matched a planted defect, and \agval{ctrlreports} reports across \agval{ncontrol} clean-site control sessions contained no fabricated defect reports.
\end{enumerate}

\section{Background and Related Work}

\paragraph{Sample size in usability testing.}
\citet{virzi1992refining} reported that four to five participants uncovered about 80\% of problems in his studies, and \citet{nielsen1993mathematical} modelled problem finding across eleven studies and proposed using early results to estimate the number of remaining problems. \citet{faulkner2003beyond} found that random five-user subsets of a 60-participant study uncovered between 55\% and 99\% of problems. \citet{lewis2001evaluation} showed that $p$ estimated from small samples is inflated and evaluated adjustments. \citet{schmettow2012sample} argued that problems differ in detectability, which makes the homogeneous model optimistic, and \citet{hertzum2001evaluator} documented the evaluator effect. In all of these studies the true set of problems is unknown, and discovery is measured against the union of what was found. The same limit is familiar in ecology, where richness estimators built from observed species, such as that of \citet{chao1984nonparametric}, are lower bounds.

\paragraph{LLM agents as synthetic users.}
WebArena \citep{zhou2024webarena} measures whether agents can complete web tasks. UXAgent \citep{lu2025uxagent} uses persona-conditioned \cite{panda2024llms} agents as simulated participants for piloting usability studies; PerceptUI \citep{bougie2026perceptui} trains persona-conditioned models to predict a user's answers about an interface; AMUSER \citep{chowdhury2026amuser} turns agent simulations on live websites into ranked improvement recommendations. \citet{seshadri2026lost} find that LLM-simulated users are unreliable proxies for real users in agent evaluations. Closest to our question, \citet{jung2026logarithmic} report that, for panels of LLM judges evaluating conversational AI, unique issue discoveries grow as a sublinear power law in panel size, with an explicit analogy to species accumulation. Our results concern what such curves can and cannot reveal: without known problems, a curve that flattens because problems run out cannot be told apart from one that flattens because the rest are out of reach.

\section{Setting}
\label{sec:setting}

A panel of $N$ sessions tests a site with $K$ problems. Let $X_k$ be the number of sessions that found problem $k$. We assume that each problem is \emph{findable} with probability $c$, independently; that a findable problem has a detection probability $p_k$ drawn from a distribution $G$, and an unfindable one has $p_k=0$; and that, given the $p_k$, sessions find problems independently. The expected share of problems found by $n\le N$ sessions drawn without replacement is
\begin{equation}
  D(n) = \frac{1}{K}\sum_{k=1}^{K}\left[1-\binom{N-X_k}{n}\Big/\binom{N}{n}\right].
\end{equation}
We fit three models by maximum likelihood:
M1, $X_k\sim\mathrm{Bin}(N,p)$ with $D(n)=1-(1-p)^n$, the classic model \citep{virzi1992refining,nielsen1993mathematical};
M2, a share $1-c$ of problems with $X_k=0$, the rest $\mathrm{Bin}(N,p)$, with $D(n)=c[1-(1-p)^n]$;
M3, as M2 but with $\mathrm{BetaBin}(N,\alpha,\beta)$, with $D(n)=c[1-\mathrm{B}(\alpha,\beta+n)/\mathrm{B}(\alpha,\beta)]$, following the heterogeneity argument of \citet{schmettow2012sample}.
$n_{90}$ is the smallest $n$ with $D(n)\ge 0.9$, or ``unreachable''.

A practitioner who does not know $K$ sees only the found problems. After $m$ sessions, let $N_f$ problems be found, $N_1$ of them once, and $\hat p$ their mean detection rate. We consider three estimates of completeness, the share of all $K$ problems found: the naive $1-(1-\hat p)^m$; the same with the adjustment of \citet{lewis2001evaluation}, $\hat p_{\mathrm{adj}}=\tfrac12(\hat p-\tfrac1m)(1-\tfrac1m)+\tfrac12\hat p/(1+N_1/N_f)$; and a zero-truncated beta-binomial fit, which estimates completeness as $1-\mathrm{B}(\alpha,\beta+m)/\mathrm{B}(\alpha,\beta)$.

\section{The Invisible-Ceiling Bias}
\label{sec:ident}

Let $\pi_m=1-\mathbb{E}_G[(1-p)^m]$ be the probability that a findable problem is found at least once in $m$ sessions, and $f(x)$, $x=0,\dots,m$, the distribution of its count.

\begin{proposition}\label{prop:ident}
Conditional on $N_f=j$, the counts of the found problems are independent and identically distributed with probabilities $f(x)/\pi_m$, $x=1,\dots,m$. This distribution depends on $G$ and $m$ only, not on $c$ or $K$. The expected true completeness is $\mathbb{E}[N_f]/K=c\,\pi_m$.
\end{proposition}

\begin{proof}
Problems are independent. Each is found with probability $c\,\pi_m$; an unfindable problem is never found, so a found problem is findable, and given that it is findable and found its count has probabilities $f(x)/\pi_m$. Conditioning on which $j$ problems were found leaves their counts independent with this law.
\end{proof}

So two studies, one in which every problem is findable and one with $K(1-c)/c$ extra problems that no session can find, produce found data with the same distribution, but differ in true completeness by a factor of $c$. No method that uses only found problems can tell them apart.

\begin{corollary}[Invisible-ceiling bias]\label{cor:bias}
Let $T$ be a completeness estimate that depends on the data only through the empirical distribution of found counts, as all three estimates above do. If $T$ is consistent when $c=1$ (as $K\to\infty$), then for every $c$ it converges to $\pi_m$, while the true completeness converges to $c\,\pi_m$. Its bias tends to $(1-c)\,\pi_m$, which we call the \emph{invisible-ceiling bias}.
\end{corollary}

\begin{proof}
As $K\to\infty$, $N_f\to\infty$ and, by Proposition~\ref{prop:ident}, the empirical distribution of found counts converges to $f(x)/\pi_m$ for every $c$. Consistency at $c=1$ means $T$ converges to $\pi_m$ for this input, so it does so for every $c$. By the law of large numbers $N_f/K\to c\,\pi_m$.
\end{proof}

Table~\ref{tab:ident} checks the corollary for the beta-binomial estimate, which is consistent at $c=1$ when $G$ is a beta distribution. With \idval{bigK} problems the simulated bias is close to $(1-c)\pi_m$ (S3: \idval{S3@10@big} vs.\ \idval{S3@10@pred} at $m=10$), and without a ceiling it is close to zero (S2). With \simval{K} problems, a realistic study size, there is additional small-sample error: in S4, where most findable problems are rare, it dominates (\idval{S4@3@sim} at $m=3$). Section~\ref{sec:agents} shows found-only estimates overstating completeness on real agent sessions, where varying detectability adds to the ceiling bias.

The bias is largest when it is least expected: late in a study, when $\pi_m$ is close to 1 and the curve of new findings has flattened, a found-only estimate approaches 100\% while the truth approaches $c$. The ceiling becomes identifiable once $K$ is known, because unfound problems are then counted: under M3, $P(X_k=0)=1-c\,\pi_N$, and the counts of found problems identify $G$ and therefore $\pi_N$. Planted defects provide exactly this, as artificial faults do for judging test suites in mutation testing \citep{demillo1978hints}.

\begin{table}[t]
\centering\small
\caption{Bias of the beta-binomial completeness estimate after $m$ sessions: the asymptotic prediction $(1-c)\pi_m$ of Corollary~\ref{cor:bias}, and simulation with \idval{bigK} problems (\idval{bigreps} replications) and with \simval{K} problems (\simval{reps} replications). Scenarios as in Section~\ref{sec:sim}.}
\label{tab:ident}
\input{tables/identifiability.tex}
\end{table}

\section{How Far the Classic Model Misleads}
\label{sec:sim}

We simulated panels of $N=\simval{N}$ sessions on $K=\simval{K}$ problems in four scenarios (Table~\ref{tab:simmodels}), each replicated \simval{reps} times: equally detectable problems (S1); problems that differ in detectability (S2); the same with a quarter never findable (S3); and mostly rare problems with $c=0.9$ (S4).

\begin{figure}[t]
\centering
\includegraphics[width=\linewidth]{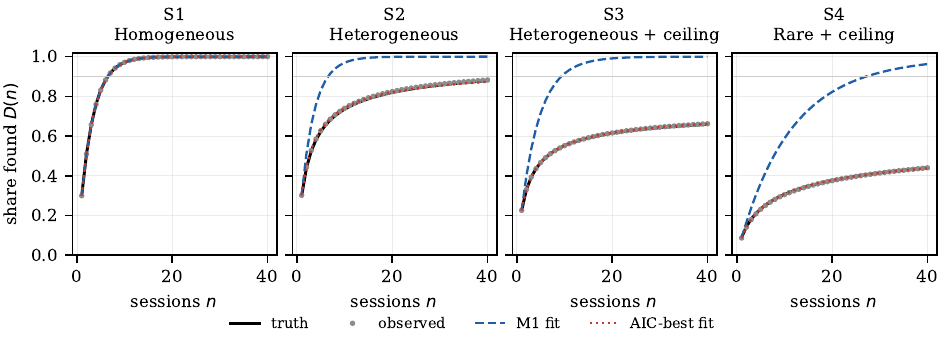}
\caption{Simulated discovery curves (mean over \simval{reps} replications). The classic model (M1, dashed) matches the truth only when all problems are equally detectable (S1). The AIC-selected model (dotted) tracks the truth. Grey line: 90\%.}
\label{fig:sim}
\end{figure}

\begin{table}[t]
\centering\small
\caption{Model recovery (\simval{reps} replications per scenario, $K=\simval{K}$, $N=\simval{N}$). $n_{90}$: median over replications in which 90\% was reachable under the fitted model; ``unr.'': share of replications in which the fitted model says 90\% cannot be reached.}
\label{tab:simmodels}
\resizebox{\linewidth}{!}{\input{tables/sim_models.tex}}
\end{table}

AIC picked the correct model in almost every replication: M1 in \simval{S1@aicM1} of S1 replications and M3 in \simval{S2@aicM3}, \simval{S3@aicM3} and \simval{S4@aicM3} of S2--S4. The classic model fails in two directions (Figure~\ref{fig:sim}). When problems differ in detectability (S2), M1 says \simval{S2@n90m1} sessions reach 90\%; \simval{S2@n90true} are needed, and M3 recovers this (median \simval{S2@n90best}). When some problems are never found (S3, S4), 90\% is unreachable, yet M1 promises it after \simval{S3@n90m1} and \simval{S4@n90m1} sessions. M3 says 90\% is unreachable in \simval{S3@unrbest} and \simval{S4@unrbest} of replications.

Stopping rules are just as optimistic. After five sessions the naive estimate overstates completeness by \simval{S2@naive@5@bias} without a ceiling (S2) and by \simval{S3@naive@5@bias} and \simval{S4@naive@5@bias} with one (S3, S4), and the error does not shrink with more sessions (\simval{S3@naive@10@bias} in S3 at $m=10$). The Lewis adjustment reduces the error at $m=3$ (S2: \simval{S2@lewis@3@bias}) but barely at $m=10$ (\simval{S2@lewis@10@bias}, against \simval{S2@naive@10@bias} for the naive estimate), and understates completeness when all problems are equally detectable (S1: \simval{S1@lewis@5@bias} at $m=5$). The beta-binomial estimate is nearly unbiased without a ceiling (S2: \simval{S2@betabinom@5@bias} at $m=5$), but its error with a ceiling is the one Section~\ref{sec:ident} predicts. The heterogeneity error can be fixed by a better model; the ceiling error cannot.

\section{What Measuring a Ceiling Costs}
\label{sec:design}

With planted defects, $K$ is known and M3 estimates $c$ directly. How precise is the estimate? We simulated a grid of designs, \calval{reps} replications each: $K\in\{30,60,120,240\}$ planted defects, $N\in\{10,20,40\}$ sessions, $c\in\{0.75,0.9\}$, and two detectability distributions, \emph{moderate} ($\mathrm{Beta}(0.6,1.4)$, mean 0.3) and \emph{rare} ($\mathrm{Beta}(0.2,1.8)$, mean 0.1). Table~\ref{tab:cal} gives the root-mean-square error of $\hat c$.

\begin{table}[t]
\centering\small
\caption{RMSE of the estimated ceiling $\hat c$ (M3) by number of planted defects $K$ and sessions $N$, \calval{reps} replications per cell.}
\label{tab:cal}
\input{tables/calibration.tex}
\end{table}

Three patterns stand out. First, the ceiling is expensive to measure. The error is 0.05 or below in only one design: moderately detectable defects, 240 of them, 40 sessions and $c=0.9$ (\calval{90@moderate@240@40@rmse}). With 60 defects and 40 sessions, the size of our testbed, it is \calval{75@moderate@60@40@rmse} at $c=0.75$ and \calval{90@moderate@60@40@rmse} at $c=0.9$: enough to tell a panel that reaches three quarters of the defects from one that reaches nearly all, not to rank panels a few points apart. Second, defects and sessions are only partly interchangeable: at $c=0.75$, going from 60 to 240 defects with 40 sessions halves the error (\calval{75@moderate@60@40@rmse} to \calval{75@moderate@240@40@rmse}), while going from 10 to 40 sessions with 60 defects reduces it from \calval{75@moderate@60@10@rmse} to \calval{75@moderate@60@40@rmse}. Third, rare defects make the ceiling almost unmeasurable: the error never falls below \calval{90@rare@240@40@rmse}, and $\hat c$ is biased low (for example \calval{90@rare@60@20@bias} at $c=0.9$, $K=60$, $N=20$), because a defect that no session happened to find looks like one that no session can find. Defects used for calibration should therefore be ones a panel finds reasonably often whenever it can find them at all.

\paragraph{Comparing panels.}
A second use of planted defects is to compare panels, for example agents with different instructions or models. We simulated two panels on the same defects that differ only in their ceiling (0.75 vs.\ 0.90), \simval{powreps} replications per setting. A likelihood-ratio test on the fitted ceilings had little power (at most \simval{pow@40@120@lrt}). McNemar's exact test on the defects found by one panel and not the other did much better: \simval{pow@40@60@mcn} at $N=40$, $K=60$, and \simval{pow@40@120@mcn} at $K=120$. Power depends more on the number of defects than on the number of sessions, because the test counts defects that separate the panels. At the scale of our own agent study (Section~\ref{sec:agents}: $K=60$, $N=10$) even this test has power only \simval{pow@10@60@mcn} against a ceiling difference of 0.75 vs.\ 0.90, so a non-significant comparison between two panels of ten sessions per site is weak evidence of equivalence.

\section{PlantedUX, and What Checkers Miss}
\label{sec:testbed}

\paragraph{Sites and defects.}
\emph{PlantedUX} consists of four small, realistic websites that we built for the purpose: an online shop, a community forum, a clinic booking system and a team expense dashboard, each with three tasks that have programmatic success checks (for example ``Book the earliest available 45-minute sports massage''). Building them ourselves gives exact control over every defect, keeps the sites licence-clean and self-hosted, and avoids applications that models may have seen in training. Each site has \tbval{persite} planted defects (Table~\ref{tab:defects}; full list and reference descriptions in Appendix~\ref{app:defects}, pages and tasks in Appendix~\ref{app:sites}). Every defect is written into the source as a marked block with a seeded and a clean variant, and a build script produces the clean site, the fully seeded site or a site with any chosen subset of defects, failing if a marker would leak into the output. The manifest records for each defect its class, page, severity (1 minor, 2 slows or confuses, 3 blocks or risks a serious error), WCAG~2.2 criteria \citep{w3c2023wcag22}, whether it lies on a task path, the personas for which it should surface, and a description that serves as the reference for matching reports.

\begin{table}[t]
\centering\small
\caption{The \tbval{defects} planted defects of PlantedUX. Persona-specific: expected to surface only for some ways of using the site (for example with a screen reader or keyboard only).}
\label{tab:defects}
\input{tables/testbed_classes.tex}
\end{table}

\paragraph{Verification.}
In a real browser (Chromium via Playwright), all 21 pages load without script errors in both the clean and the seeded build; a scripted user completes all \tbval{tasks} tasks on the clean build; and for each of the \tbval{defects} defects a dedicated probe confirms that it is present when seeded and absent when clean (\tbval{defects}/\tbval{defects}; procedure in Appendix~\ref{app:verify}). For agent studies on the testbed we also built an agent harness in which personas are enforced by the environment (a screen-reader agent sees only the accessibility tree; a keyboard agent can only press keys; a low-vision agent sees a 400\%-zoomed viewport), and a matching pipeline that maps free-text problem reports to defects without seeing which agent wrote them (Appendix~\ref{app:harness}). Both were tested end to end with scripted agents; Section~\ref{sec:agents} reports the first study that uses them with live models.

\paragraph{What an automated checker finds.}
Automated accessibility checkers are the cheapest baseline that any synthetic panel has to beat. We ran axe-core \ckval{axe}, a widely used open-source checker, in its default configuration. To attribute every finding exactly, we built \tbval{defects} single-defect sites, each identical to the clean site except for one defect, and ran the checker on every page of the site and on the page state that the defect's verification probe drives to, in both builds. A defect counts as flagged if some rule marks more elements in the single-defect build than in the clean build. Repeated scans of the clean build were identical (\ckval{nondet} differences). We then checked whether each flagged rule describes the defect itself (protocol and every judgement in Appendix~\ref{app:checker}).

\begin{table}[t]
\centering\small
\caption{Planted defects found by axe-core \ckval{axe} on single-defect builds. ``Any rule flagged'': the defect changed some checker result; ``defect found'': the flagged rule describes the defect.}
\label{tab:axe}
\input{tables/checker_classes.tex}
\end{table}

The checker flagged \ckval{det} of the \ckval{n} defects, and in \ckval{on} of them the flagged rule describes the defect: images without a text alternative, low-contrast text, unnamed buttons, and pages without a heading (Table~\ref{tab:axe}). In the other \ckval{offtarget}, the defect changed an unrelated result: a calendar that cannot be operated without a mouse was flagged only for colour contrast, and a dialog that does not manage focus only for content outside landmarks. The checker found \ckval{ontied} of the \ckval{wcagtied} defects tied to a WCAG criterion, none of the \ckval{sev3} severity-3 defects, and nothing in navigation, feedback or content. The \ckval{missed} remaining defects show up only when someone, or something, uses the site: a quantity control that cannot be reached by keyboard, a discount code that is silently ignored, a ``Saved!'' message for settings that were not saved. This is the space a synthetic panel must cover, and the space in which its discovery curve must be calibrated.

\section{Agents on PlantedUX}
\label{sec:agents}

We now put agents on the testbed. The experiment measures, with the ground truth of Section~\ref{sec:testbed} known exactly: what a repeated-agent panel finds (E1), whether diverse panels find more than a repeated identical agent (E2), how often agents report problems that are not planted (E3), and whether early sessions predict completeness (E4).

\paragraph{Sessions.}
\agval{nsessions} sessions ran through an OpenAI-compatible endpoint (DeepInfra), each one model, one persona, one site, all three tasks, at most 60 browser steps, temperature 0.7. The standard model everywhere is GLM-5.3-Flash (Z.ai), a small open-weight vision-language model chosen after a pilot in which it completed tasks and reported defects at a fraction of the cost of larger models. Four panels of ten sessions per site test the seeded sites: P1 \emph{identical} (same model, persona and instructions every session), P2 \emph{instruction-diverse} (four wordings of the tester instructions), P3 \emph{persona-diverse} (default, screen-reader, keyboard-only and low-vision personas, enforced by the environment), and P4 \emph{model-diverse} (GLM-5.3-Flash, Qwen3-VL-30B-A3B and Qwen3-VL-235B-A22B, the same default persona). A control panel C runs the same four personas on the \emph{clean} sites. Two P4 sessions were cut off mid-run and are excluded, leaving 158 seeded and \agval{ncontrol} control sessions (Table~\ref{tab:agentsessions}). 


\begin{table}[t]
\centering\small
\caption{The \agval{nsessions} completed sessions. fin./lim./NA: sessions that finished, hit the 60-step limit, or stopped without a tool call. Tasks ok: share of the three tasks per session completed (programmatic checks). Defects: distinct planted defects found (control: reports that matched a planted defect, i.e.\ false positives). False: distinct unmatched issue types.}
\label{tab:agentsessions}
\input{tables/agents_sessions.tex}
\end{table}

Two harness adaptations proved necessary for the smaller models and are applied to every session identically (details and exact texts in Appendix~\ref{app:agents}): only the newest screenshot is kept in the model's context, older ones being replaced by a note, because the endpoint caps the number of images per request; and after four identical consecutive actions the environment appends a note telling the agent to try something else, which keeps a single degenerate loop from consuming the step budget the way it would consume a human tester's patience.

\begin{figure}[t]
\centering
\includegraphics[width=\linewidth]{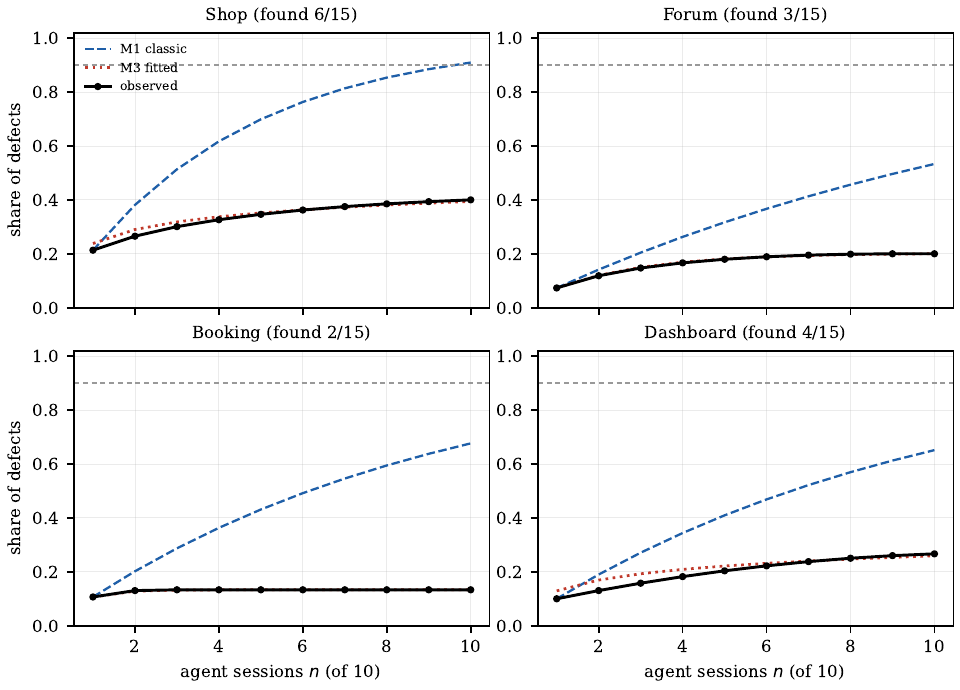}
\caption{Discovery curves of the identical panel P1 (\agval{p1found} of \tbval{defects} defects in 40 sessions; ten sessions per site). Black: observed share of the site's 15 defects found by $n$ of the ten sessions. Dotted: AIC-selected fitted model; dashed: classic M1. Grey line: 90\%. The fitted ceiling $\hat c$ and $n_{90}$ are in Table~\ref{tab:agente1}.}
\label{fig:agentcurves}
\end{figure}

\paragraph{E1: What one repeated agent finds.}
The identical panel found \agval{p1found} of the \tbval{defects} defects (Table~\ref{tab:agente1}, Figure~\ref{fig:agentcurves}). The observed curves are far from flat --- every additional session still finds something --- but they are far from 90\%: after ten sessions per site, 13--40\% of a site's defects had been found. AIC selects the ceiling model M2 on two sites, with fitted ceilings of 0.13 (booking) and 0.20 (forum): the panel's own data says that four fifths of those sites' defects were never reachable by it in these runs. On the other two sites AIC selects the heterogeneous M3 with a fitted ceiling near one and very rare defects (mean detection 0.13--0.24): there the panel is weak not because most defects are unreachable but because most are hard. The classic model M1, fitted to the same data, promises 90\% coverage after \agval{shopn90m1}--\agval{bookingn90m1} sessions per site; the AIC-selected models put 90\% out of reach everywhere. This is precisely the failure mode of Sections~\ref{sec:ident}--\ref{sec:sim}, now on real data.

\begin{table}[t]
\centering\small
\caption{Identical panel (P1, GLM-5.3-Flash, ten sessions per site). $D(10)$: share of the site's 15 defects found by all ten sessions. $\hat c$: fitted ceiling of the AIC-selected model (``--'': ceiling at 1, heterogeneous detectability instead). $n_{90}$: sessions the fitted model says 90\% needs; ``unr.'': unreachable.}
\label{tab:agente1}
\input{tables/agents_e1.tex}
\end{table}

\paragraph{E2: Does diversity find more?}
Panels found \agval{p1found} (identical), \agval{p2found} (instructions), \agval{p3found} (personas) and \agval{p4found} (models) distinct defects. The persona-diverse panel found the most: the screen-reader and keyboard personas surface accessibility defects that the default view never hits (four accessibility-class defects for P3 against none for P1; Table~\ref{tab:agentclasses}). But the paired comparisons are not significant: McNemar's exact test, pooled over the \tbval{defects} defects, gives $p=\agval{mcnp}$ for P1 vs.\ P3 ($b=3$, $b'=9$), $p=0.50$ for P1 vs.\ P2 ($b=0$, $b'=2$) and $p=1.0$ for P1 vs.\ P4 ($b=4$, $b'=3$) (Table~\ref{tab:agentmcnemar}). This is what Section~\ref{sec:design} predicts: at $K=60$, $N=10$, the paired test has power \simval{pow@10@60@mcn} even against a ceiling difference as large as 0.75 vs.\ 0.90. The practical reading is not ``diversity does not help'' but ``this design cannot certify that it does''; the ranking P3 $>$ P2 $>$ P1 is consistent with the simulation but needs more defects or sessions to be established, which is exactly the calibration Table~\ref{tab:cal} prices.

\begin{table}[t]
\centering\small
\caption{Panel comparisons, paired by defect (McNemar's exact test, two-sided, pooled over the \tbval{defects} defects of the four sites). $b$: defects found by panel A only; $b'$: by panel B only.}
\label{tab:agentmcnemar}
\input{tables/agents_mcnemar.tex}
\end{table}

\begin{table}[t]
\centering\small
\caption{Distinct planted defects found per defect class and panel, and by axe-core (Section~\ref{sec:testbed}). A accessibility, N navigation, F feedback, C content/clarity. Classes have 16, 16, 16 and 12 defects.}
\label{tab:agentclasses}
\input{tables/agents_classes.tex}
\end{table}

\paragraph{E3: False reports.}
Agents emitted \agval{reports} free-text problem reports on the seeded sites; \agval{prec} of them describe a planted defect. The unmatched ones fall into only ten distinct issue types, most of them real properties of the sites that the planted list does not cover: two comboboxes sharing one accessible name, a native date input that rejects typed input, an agent mis-reading a colour filter that in fact works, and failures caused by the agents' own stale element references. On the \agval{ncontrol} clean-site control sessions, agents produced \agval{ctrlreports} reports in total, \agval{ctrliss} distinct non-planted issues, and no fabricated defects; \agval{ctrlfalse} control report described an unresponsive month filter and was matched to DSH-N4, but that session ran on the clean site, where that defect does not exist, so the match is a false positive. Per session, that is 0.31 reports on clean sites against 2.8 on seeded ones, and a false-positive rate of about one matched planted defect per 16 clean sessions. Precision is high; the residual errors are attributed symmetrically because the matcher never sees which variant a session ran on.

\paragraph{E4: Do early sessions predict completeness?}
For each site and the first $m$ sessions of the identical panel we computed the three completeness estimators of Section~\ref{sec:setting} from the defects found so far, against the truth known from the planted defects (Table~\ref{tab:agente4}). The naive estimate claims 96--100\% completeness after as few as three sessions, when the truth is \agval{truth3}; its measured bias is \agval{naivebias3} to \agval{naivebias} and does not shrink with $m$. The Lewis adjustment helps early ($m=3$: bias \agval{lewisbias3}) but not later ($m=10$: \agval{naivebias}), exactly as in the simulation of Section~\ref{sec:sim}. The beta-binomial estimator has small mean bias at $m=3,5$ (\agval{bbias3}, \agval{bbias10} at $m=10$) but is unstable at this scale --- with only two or three defects found it returns 0 or 1 on half the site-by-$m$ cells --- so its error (RMSE \agval{brmse3}--\agval{brmse10}) is as large as the naive error in RMSE terms at $m=3$. The real-data pattern mirrors the simulation: the homogeneous estimators overstate completeness through both heterogeneity and the ceiling; the beta-binomial estimator, which could correct the first, needs more data than a 60-defect, ten-session study provides, and no found-only estimator can correct the second.

\begin{table}[t]
\centering\small
\caption{Stopping rules on real data (identical panel, $m$ sessions per site, averaged over the four sites). ``True'': share of the site's 15 planted defects found in the first $m$ sessions. Bias and RMSE of the three completeness estimators over the four sites.}
\label{tab:agente4}
\input{tables/agents_e4.tex}
\end{table}

\paragraph{What agents find that checkers do not.}
Across all four panels the agents found \agval{foundall} of the \tbval{defects} defects at least once (Appendix~\ref{app:agents} lists every defect). \agval{foundaxe} of these are missed by axe-core, including five of the eight severity-3 defects (the checker found none); three checker findings were not found by any agent session, so the two methods together cover \agval{unionaxe} of \tbval{defects}. The classes differ as expected: agents find navigation, feedback and content defects that checkers cannot see, while the checker's four findings are all accessibility defects --- three of which no agent found, since a screenshot-level persona has no reason to complain about a missing \texttt{alt} attribute it is not shown. The most-found defects (found by 40--53 of the 158 seeded sessions) are the inaccessible calendar, the contradictory cancellation policy and the silently truncated decimal amounts; the never-found ones include defects whose seeded state no persona was shown (for example a colour-only status indicator) and defects behind flows the agents rarely reached. Which defects a panel can reach is exactly what the ceiling $c$ measures, and the planted manifest makes it visible defect by defect.

\section{Discussion}

\paragraph{Recommendations.}
The four takeaways of Figure~\ref{fig:teaser} summarise what our results support, and the agent data adds two. In practice: fit a model that allows heterogeneous detectability and a ceiling, and report $n_{90}$ as unreachable when the fitted ceiling is below 90\%; report completeness estimated from found problems as an upper bound, since it measures the share of \emph{findable} problems found --- on our real panel this bound was 95--99\% where the truth was \agval{truth10}; calibrate the ceiling with enough problems known in advance (Section~\ref{sec:design}), and read $\hat c$ as the share of problems of that kind the panel can reach --- here 0.13--0.20 on two of four sites for a small repeated agent; and compare panels on the same planted problems with a paired test, sizing the study first, because at tens of sessions the test is far underpowered (Sections~\ref{sec:design} and~\ref{sec:agents}). Persona diversity is the one panel manipulation with a clear mechanistic reason to help --- it changes what the agent can perceive --- and it produced the largest gain in our data, but certifying that gain needs more defects than a four-site testbed provides.

\paragraph{Beyond usability.}
Sections~\ref{sec:ident}--\ref{sec:design} use only the record of which runs found which problems, so they carry over to any repeated search by agents. In red-teaming, the ceiling is the share of failure modes that no attacker configuration elicits; in agent-based bug or vulnerability finding, the share of faults no run reaches; for panels of LLM judges \citep{jung2026logarithmic}, the share of issues no judge raises. In each case a flattening curve of new findings shows that the panel has stopped finding things, not that nothing is left, and a completeness estimate from the findings carries the invisible-ceiling bias. The remedy is the same as here and as in mutation testing \citep{demillo1978hints}: plant problems whose existence is known, and measure what share of them the panel finds.

\paragraph{Scope and limitations.}
The proposition rests on independence: problems are findable independently, and sessions are independent given a problem's detectability. Agent sessions that share a model may be correlated in ways this does not capture. Correlation lowers the effective number of sessions, which slows discovery, but it does not remove the ceiling problem: a problem that no session finds leaves no trace in either case. The simulation scenarios span plausible cases rather than being estimated from agent data. Planted defects in purpose-built sites may be easier or harder to find than natural ones, so $\hat c$ measured on a testbed describes a panel's reach on defects of that kind, not on every site. The checker baseline uses one tool in its default configuration and scans page states rather than full task flows; other tools or rule sets may find somewhat more. Finally, a synthetic panel is not a substitute for people: personas enforced by the environment imitate an interaction constraint, not a person's experience, and simulated users can misrepresent real populations \citep{seshadri2026lost}.

The agent study has its own limits, which the planted manifest makes easy to state. Ten sessions per site is small: single-site fits of three-parameter models on 15 defects carry wide errors (Section~\ref{sec:design}), the panel comparisons are underpowered by construction, and the beta-binomial stopping-rule estimator is unstable when only a handful of defects has been found. The standard model is one small open-weight model chosen for cost; larger models would reach further --- P4's mixed panel found fewer defects but cost five times as much as P1 --- and the absolute numbers here should not be read as bounds on what any agent panel can find. Reports were matched to defects by coding rather than by the model-based matcher of Appendix~\ref{app:harness}, so the matching reflects one coder's reading of each report against the defect reference descriptions; the cluster-level coding, the adjudication probes and the full per-report output are released with the analysis scripts so that the matching can be audited and re-done by a second coder, and the kappa-style double coding recommended for deployment was not performed. The loop guard and the image-history policy change what agents experience (Appendix~\ref{app:agents}); both are applied to every session alike, but other harnesses will measure somewhat different panels.

\section{Conclusion}
A problem-discovery curve answers ``how many agents?'' only if it can see what the agents miss, and a curve built from found problems cannot. When a share $1-c$ of problems is out of reach, every completeness estimate built from found problems that works without a ceiling suffers the invisible-ceiling bias $(1-c)\pi_m$, and the classic model promises coverage that never arrives. On \agval{nsessions} real agent sessions over a testbed with \tbval{defects} planted defects, the overstatement was not hypothetical: stopping-rule estimates claimed 95--99\% completeness where the truth was \agval{truth10}, and the fitted ceilings --- invisible without the planted defects --- ranged down to 0.13. Planted problems make the ceiling measurable; we introduce PlantedUX, \tbval{defects} verified defects in four websites, \ckval{missed} of which an automated checker does not find, and specify the testbed, the harness, the matching and every procedure behind the numbers in this paper in the appendices.

\section*{Data Statement}
The \agval{nsessions} agent sessions ran against self-hosted copies of purpose-built websites on the loopback interface; no external site was contacted (third-party requests are blocked by the harness), and no real orders, accounts or payments exist. Model usage cost \pounds 9.28 in total. The paper reports exact model strings and dates (Appendix~\ref{app:agents}); raw session traces, system prompts, the report-to-defect matches and all analysis scripts accompany the release so that every number can be recomputed. Claude (Anthropic) was used for assistance in drafting text, writing code, running the simulations and the checker study, and checking the bibliographic records. 

\bibliographystyle{plainnat}
\bibliography{refs}

\appendix
\section*{Appendices}
Appendices~\ref{app:defects}--\ref{app:verify} specify the testbed; Appendices~\ref{app:harness} and~\ref{app:checker} specify the agent harness and the checker study; Appendix~\ref{app:agents} specifies the agent experiment of Section~\ref{sec:agents}; Appendices~\ref{app:models}--\ref{app:software} specify the models, estimators, simulation designs and software. Results that depend only on the models and simulations (Sections~\ref{sec:ident}--\ref{sec:design}) can be reproduced exactly up to Monte Carlo error from Appendices~\ref{app:models} and~\ref{app:sims}. The checker result (Section~\ref{sec:testbed}) depends on the markup of a rebuilt testbed; a reimplementation that follows Appendices~\ref{app:defects}--\ref{app:checker} should give the same qualitative picture, though individual rule hits may differ. The agent results depend on the models behind a hosted endpoint, which may change or disappear; the released traces preserve the raw behaviour.

\section{The PlantedUX Defects}
\label{app:defects}
Table~\ref{tab:defectlist} summarises the \tbval{defects} defects. Personas for which each defect is expected to surface: D default (screenshot and page text), SR screen-reader, K keyboard-only, LV low-vision; ``all'' means every persona. Path: on the path of at least one task. WCAG: success criteria of WCAG~2.2 \citep{w3c2023wcag22} that the defect violates. axe: ``found'' if axe-core flags the defect itself, ``other'' if the defect changed an unrelated result (Appendix~\ref{app:checker}). Severity: 1 minor, 2 slows or confuses, 3 blocks or risks a serious error. Table~\ref{tab:defectdesc} then gives, for each defect, the page(s) on which it appears, the tasks whose path it lies on, and its reference description. The reference description states the problem as a user would experience it; it is the text against which free-text problem reports are matched, and it is the specification from which the seeded variant of the site is built.

{\footnotesize
\setlength{\LTcapwidth}{\linewidth}
\input{tables/defect_list_full.tex}

\input{tables/defect_desc_full.tex}
}

\section{Sites, Pages and Tasks}
\label{app:sites}

\paragraph{Construction.} Each site is a small static website written in plain HTML, CSS and JavaScript, without frameworks or server-side logic; the four sites share one base stylesheet and together comprise about 100\,kB of source. All content (product catalogue, forum threads, appointment slots, expenses) is hard-coded in each site's script, product images are generated inline SVG, and no external resource is loaded. Everything a user changes (basket, orders, discount code, replies, new threads, notification settings, bookings, added expenses, display preferences, exports) is kept in the browser's \texttt{sessionStorage}, so every fresh browser context starts from the same state and task success can be read from storage at the end of a session. Sites are served by a static HTTP server on the loopback interface. The pages are (21 in total):
\begin{itemize}
  \item \emph{Fernleaf Home} (shop, homeware): home/product grid, product page, basket, checkout, order confirmation, returns policy.
  \item \emph{Allotment Commons} (forum, allotment gardening): home with category and thread lists, category page, thread page (multi-page threads), new-thread form, notification settings, search results.
  \item \emph{Harbour Physio} (booking, physiotherapy clinic): home with treatments and clinicians, four-step booking form (treatment; date and time from a calendar; personal details; check and confirm), booking-done page, manage-booking page (find by reference and surname, then move or cancel), cancellation policy.
  \item \emph{Tally} (dashboard, team expenses in euros): overview with key figures and a spending-by-category bar chart, paginated expenses table (10 rows per page) with search, category and month filters, an add-expense dialog, deletion and CSV export, settings, and profile.
\end{itemize}

\paragraph{Tasks.} Table~\ref{tab:tasks} gives the three tasks per site verbatim, together with the identity sentence given to the tester. Success is checked programmatically at the end of a session from the stored state: shop T1, the basket or an order contains at least two of the Sage mug; T2, the applied or ordered code is LEAF10 (LEAF15 is invalid by design); T3, an order exists with express (next-working-day) delivery, postcode BS1\,4QA and the saved card. Forum T1, a reply in the brassica-slug thread mentions beer; T2, a new thread in Pests \& Diseases carries both tags; T3, stored settings have reply emails off and a weekly digest. Booking T1, a booking exists for the 45-minute sports massage on 3 November 2026 at 14:30 under the surname Rivera (the earliest slot; the calendar opens on December when BKG-N4 is seeded); T2, Patel's booking is moved to 13 November 2026; T3, the final answer contains ``24'' (hours). Dashboard T1, the final answer equals the September 2026 Travel total of the clean build (1509.97, tolerance 0.01); T2, an added expense matches the description, category Travel, amount 23.40 and date 14 October 2026; T3, the display currency is GBP and at least one export has been made.

{\footnotesize
\setlength{\LTcapwidth}{\linewidth}
\input{tables/tasks_list_full.tex}
}

\section{Defect Implementation and Verification}
\label{app:verify}

\paragraph{Seeded and clean variants.} Every defect is implemented as one or more marked blocks in the site sources, each holding a seeded variant (the defect) and an optional clean variant (the correct behaviour); a defect may span several files (for example markup and script). A build step takes a set of active defects and emits, for every block, the seeded variant if its defect is active and the clean variant otherwise, dropping all marker lines. This yields the \emph{clean} build (no defect active), the \emph{seeded} build (all \tbval{defects} active) and, for the checker study, \tbval{defects} \emph{single-defect} builds. The build fails if a block is unclosed or nested, if a marked defect is missing from the defect list or vice versa, if a block lies outside its site, or if any marker text would reach the output. Defects are independent by construction: no block depends on another defect being active, so any subset can be built. Each clean variant is the conventional correct design (for example a real \texttt{<button>} with an accessible name, a visible \texttt{<label>}, an error message naming the field, a confirmation step before cancelling), so that the only difference between builds is the defect as described in Table~\ref{tab:defectdesc}.

\paragraph{Browser verification.} All checks run in Chromium driven by Playwright, one fresh browser context per check (default 1280$\times$720 viewport), with page errors and console errors recorded. (1)~Every one of the 21 pages loads without a script or console error in both the clean and the seeded build. (2)~A scripted user follows a fixed action sequence for each site and completes all \tbval{tasks} tasks on the clean build, each confirmed by the success check above. (3)~For each defect, a \emph{probe} consists of a short action sequence that drives the site to the state in which the defect shows (for example: put two mugs in the basket, open the checkout, press ``Place order'') followed by a JavaScript predicate on the resulting page that is true if and only if the defect is present. Examples: SHP-A1, some product image in the grid lacks an \texttt{alt} attribute; SHP-A4, the WCAG contrast ratio of the price text against its background is below 4.5; SHP-F3, after entering the invalid code LEAF15 the code message element is empty; FOR-A3, the home page has no \texttt{<h1>}; FOR-N2, the only ``Start a new thread'' link follows the thread list in document order; SHP-A2, the quantity ``+'' control is not a \texttt{<button>}. Probes for other operability defects likewise test the element type, role or accessible name of the control, and probes for feedback defects perform the triggering action and test the message or state that follows. A defect passes verification only if its probe is true on the seeded build and false on the clean build; all \tbval{defects} pass.

\section{Agent Harness}
\label{app:harness}
Personas are enforced by what the environment shows and accepts, not by the prompt. \emph{Default}: a screenshot, the page text and a numbered list of interactive elements; actions refer to element numbers. \emph{Screen reader}: only the accessibility tree (no screenshot, no HTML); actions name an element by role and accessible name. \emph{Keyboard}: a screenshot and a description of the focused element; only key presses (Tab, Shift+Tab, Enter, Space, Escape, arrows, Home, End, Page Up/Down, Backspace) and typing. \emph{Low vision}: a 320$\times$256 CSS-pixel viewport rendered at 4$\times$ (400\% zoom), screenshot only, clicks at coordinates. Every session receives one site, its identity sentence and its three tasks, has at most \tbval{maxsteps} steps, and reports problems through a \texttt{report\_problem} tool. The system prompt is:
\begin{quote}\small\raggedright
You are taking part in a usability test of the website ``\{site name\}''. \{identity\}\\
How you use the computer: \{persona description\}\\
Your tasks, in order: \{numbered tasks\}\\
Work through the tasks the way an ordinary visitor would.\\
Whenever something makes the website hard to use, confusing, inaccessible to you, or broken, call report\_problem straight away, before carrying on. Report each distinct problem once, in your own words, saying where it was and how it affected you. Only report problems you actually experienced; it is fine to report none.\\
Use only the tools you have. Each tool result shows you the page as you perceive it. If a task cannot be completed, say so in a problem report and move on. When you have attempted every task, call finish, giving answers to any task that asks a question.
\end{quote}
Reports are matched to defects by a separate step that sees only the report text, the site and the reference descriptions of that site's defects (Table~\ref{tab:defectdesc}), not the persona, panel or model that produced the report. A report matches a defect if it describes the same underlying issue, even if worded differently or described only as a symptom, but not if it merely concerns the same page; most reports match at most one defect. Unmatched reports are grouped into distinct issues. The model-based matcher sketched here was not used in the experiment of Section~\ref{sec:agents}; Appendix~\ref{app:agents} describes the matching actually performed.

\section{Checker Study Protocol}
\label{app:checker}
We used axe-core \ckval{axe} in its default configuration (all default rules, no tag filter). A scan opens a fresh browser context, performs an action sequence, waits 150\,ms, injects axe-core into the page and runs it on the whole document, recording for every rule the number of elements it marks as a \emph{violation} and, separately, as \emph{incomplete} (``needs review''). For the clean build we scanned each of the 21 pages twice after loading it; the two scans never differed (\ckval{nondet} differences). For each defect we then scanned, in its single-defect build and in the clean build, (a)~every page of the defect's site after loading, and (b)~the state reached by the defect's verification probe (Appendix~\ref{app:verify}). A defect counts as \emph{flagged} if, in some scanned state, some rule marks more elements as violations in the single-defect build than in the clean build. Because exactly one defect differs between the two builds, every such increase is caused by that defect. Increases only in ``needs review'' results were recorded but do not count as flagged. For every flagged defect, and every defect with a ``needs review'' increase, we judged whether the rule describes the defect as stated in Table~\ref{tab:defectdesc} (``found'') or only a side effect of its markup. Table~\ref{tab:checkerreview} lists every such case; all other defects produced no difference at all.

\begin{table}[h]
\centering\footnotesize
\caption{Every defect for which axe-core \ckval{axe} produced a difference between the single-defect and the clean build, with the rules involved and our judgement.}
\label{tab:checkerreview}
\input{tables/checker_review.tex}
\end{table}

\section{Agent Experiment Protocol}
\label{app:agents}
This appendix specifies every choice behind Section~\ref{sec:agents}.

\paragraph{Models and endpoint.} All sessions ran through the DeepInfra OpenAI-compatible endpoint (\texttt{api.deepinfra.com/v1/openai}), with the key supplied as an environment variable. Models: GLM-5.3-Flash (\texttt{zai-org/GLM-5.3-Flash}), Qwen3-VL-30B-A3B-Instruct (\texttt{Qwen/Qwen3-VL-30B-A3B-Instruct}) and Qwen3-VL-235B-A22B-Instruct. Sampling: temperature 0.7, at most 4096 output tokens per call; no other sampling parameter was set. Prices used for cost accounting are the endpoint's published rates of that day (GLM-5.3-Flash \$0.15/\$0.50, Qwen30B \$0.15/\$0.60, Qwen235B \$0.20/\$0.88 per million input/output tokens). The standard model was chosen after a three-model pilot (two full sessions each on shop, forum, booking and dashboard): GLM-5.3-Flash completed sessions and reported defects at 2--4\,s per step and \$0.01--0.06 per session, where the two Qwen models were 3--15$\times$ slower per step, cost \$0.15--0.34 per session and more often stagnated; the reported P4 numbers include both Qwen models so that the comparison does not depend on the pilot's choice.

\paragraph{Panels.} Ten sessions per site per panel, interleaved across panels and sites in a fixed random order (seed 20261208). P1: model GLM-5.3-Flash, default persona, neutral instruction. P2: GLM-5.3-Flash, default persona, instructions cycled neutral/hurried/careful/edge-cases. P3: GLM-5.3-Flash, personas cycled default/screen-reader/keyboard/low-vision, neutral instruction. P4: models cycled Qwen3-VL-235B/Qwen3-VL-30B/GLM-5.3-Flash, default persona, neutral instruction; two sessions did not finish before the run was stopped and are excluded (38 sessions). Control C: GLM-5.3-Flash, personas cycled as in P3, clean build, four sessions per site.

\paragraph{Harness adaptations.} Two changes from the harness of Appendix~\ref{app:harness} were applied identically to every session. (1)~\emph{Image history}: the endpoint rejects requests with more than 30 images, and the append-only history would exceed that in any long session; at every model call, screenshots in the history except the newest are replaced by the note ``[A screenshot was shown here at the time; it is no longer available.]''. The full page text and element list of every step are retained. (2)~\emph{Loop guard}: if the agent repeats the same action with the same arguments four times in a row, the result of the fourth action is extended by this environment note, added to the model's context but not to the session's problem reports:
\begin{quote}\small\raggedright
[System note] You have now repeated the same action $n$ times in a row with no effect. A real tester would stop and try something else: re-read the current page state, choose a different action, report what is blocking you with report\_problem, or move on to the next task.
\end{quote}
Without it, pilot sessions showed smaller models repeating a stale element reference for tens of steps, which would measure loop persistence rather than defect discovery. Session status, per-step traces with all tool calls and results, system prompts and token usage are logged for every session.

\paragraph{Matching.} The \agval{reports} reports of the seeded sessions and the \agval{ctrlreports} reports of the control sessions were matched to defects as follows. Reports were grouped into clusters per site by normalised text (lower-cased, punctuation removed); the 294 clusters were coded one by one against the reference descriptions of Table~\ref{tab:defectdesc}, blind to panel, persona, model and site variant (the coder saw only report text and defect descriptions). Coding decisions: a cluster matches a defect when the report describes the same underlying issue as the reference description, including partial or symptom-only descriptions; most clusters match one defect, thirteen match two and one matches three (for example ``no discount code field anywhere and unlabelled delivery options'' matches SHP-N4 and SHP-C1, and one report matches the quantity controls, the missing confirmation and the missing basket link at once). Eleven clusters whose reports describe something no planted defect covers were assigned distinct issue identifiers; before coding, four of the ambiguous large clusters were adjudicated by scripted browser checks of the clean and seeded builds (the booking ``Book an appointment'' button, the dashboard Expenses links, the shop colour filter and the forum ``Invalid input.'' validation all work in both builds, so reports blaming them are agent-side errors). The coding of all 294 clusters is part of the released analysis (one JSON file mapping cluster to defect identifiers), so the matching is fully auditable and can be re-coded or double-coded. 


\paragraph{Sessions table.} Table~\ref{tab:agentdefects} lists, for each planted defect, which panels found it (any session) and whether axe-core finds it.

\input{tables/agents_defects.tex}

\section{Models, Estimators and Fitting}
\label{app:models}

\paragraph{Likelihoods.} With $K$ problems, $N$ sessions and counts $X_k\in\{0,\dots,N\}$, let $f(x)$ be the binomial or beta-binomial probability of $x$ detections. M1 has $f(x)=\binom{N}{x}p^x(1-p)^{N-x}$ for every problem. M2 and M3 are zero-inflated: the log-likelihood contribution of problem $k$ is $\log\{(1-c)+c f(0)\}$ if $X_k=0$ and $\log c+\log f(X_k)$ otherwise, with $f$ binomial (M2) or beta-binomial, $f(x)=\binom{N}{x}\mathrm{B}(x+\alpha,N-x+\beta)/\mathrm{B}(\alpha,\beta)$ (M3). In Sections~\ref{sec:sim} and~\ref{sec:design} the total $K$ is known, so the counts of all $K$ problems, including zeros, enter the likelihood. In Section~\ref{sec:agents} (E1) the models are fitted per site to the counts of that site's 15 defects over its ten P1 sessions. The real-data fits use the same code and starting grid as the simulations; fitted parameters and log-likelihoods are in the released results file.

\paragraph{Fitting.} M1 has the closed form $\hat p=\sum_k X_k/(NK)$, clipped to $[10^{-9},1-10^{-9}]$. M2 is fitted on $(\mathrm{logit}\,c,\mathrm{logit}\,p)$ and M3 on $(\mathrm{logit}\,c,\mathrm{logit}\,\mu,\log\phi)$ with $\alpha=\mu\phi$, $\beta=(1-\mu)\phi$ and $\log\phi$ clipped to $[-4,9]$. Both are maximised with Nelder--Mead (SciPy; \texttt{xatol} $10^{-7}$, \texttt{fatol} $10^{-9}$; at most 4000 iterations for M2 and 6000 for M3) from every point of a grid of starting values, keeping the best optimum: $c_0\in\{0.6,0.9,0.99\}$ and $p_0\in\{0.05,0.2,0.5\}$ for M2 (9 starts); $c_0\in\{0.6,0.9,0.99\}$, $\mu_0\in\{0.1,0.3,0.6\}$ and $\log\phi_0\in\{0,2,5\}$ for M3 (27 starts). The model with the lowest $\mathrm{AIC}=2q-2\hat\ell$ is selected, with $q=1,2,3$ parameters for M1--M3. For a fitted model, $n_{90}$ is the smallest $n\in\{1,\dots,1000\}$ with fitted $D(n)\ge 0.9$, and ``unreachable'' if there is none; the true $n_{90}$ is computed the same way from the true curve.

\paragraph{Discovery curves.} The observed curve is the exact expectation over subsets in Section~\ref{sec:setting}, $D(n)=1-K^{-1}\sum_k\binom{N-X_k}{n}/\binom{N}{n}$, which does not depend on the order of sessions. The fitted curves are $1-(1-p)^n$ (M1), $c[1-(1-p)^n]$ (M2) and $c[1-\mathrm{B}(\alpha,\beta+n)/\mathrm{B}(\alpha,\beta)]$ (M3). Figure~\ref{fig:sim} shows, for each scenario, the mean over replications of the observed curve, of the fitted M1 curve and of the fitted curve of the AIC-selected model. Figure~\ref{fig:teaser} shows, for S3, the exact true curve $c\,\pi_n$, its found-only limit $\pi_n$, and the mean fitted M1 curve from the S3 simulation. Figure~\ref{fig:agentcurves} shows, per site, the observed curve of the ten P1 sessions with the M1 curve and the AIC-selected fitted curve; the pooled panel curves of Section~\ref{sec:agents} average the four per-site curves session by session (for P4, nine sessions on two sites; the pooled curve is truncated to the common length).

\paragraph{Completeness estimates from found problems.} These use only the counts $X_k^{(m)}$ of the first $m$ sessions, and only problems with $X_k^{(m)}>0$; let $N_f$ be their number and $N_1$ the number found exactly once. With $\hat p=\sum_{k:X_k^{(m)}>0}X_k^{(m)}/(mN_f)$, the \emph{naive} estimate is $1-(1-\hat p)^m$. The \emph{Lewis-adjusted} estimate replaces $\hat p$ by $\hat p_{\mathrm{adj}}=\tfrac12(\hat p-\tfrac1m)(1-\tfrac1m)+\tfrac12\hat p/(1+N_1/N_f)$, clipped to $[10^{-6},1-10^{-6}]$. The \emph{beta-binomial} estimate fits a zero-truncated beta-binomial to the found counts, maximising $\sum_{k:X_k^{(m)}>0}[\log f(X_k^{(m)})-\log(1-f(0))]$ with $f$ beta-binomial on $m$ trials (same parameterisation as M3, Nelder--Mead from the 9 starts $\mu_0\in\{0.1,0.3,0.6\}$, $\log\phi_0\in\{0,2,5\}$, at most 4000 iterations), and returns $1-\mathrm{B}(\alpha,\beta+m)/\mathrm{B}(\alpha,\beta)$. An estimate is undefined (and the replication dropped for that estimate and $m$) when no problem has been found, or, for the beta-binomial, fewer than two. In Section~\ref{sec:agents} (E4) the four sites give four replications per $m$; bias and RMSE are the mean and root mean square of estimate minus truth over those four. The true completeness is the share of all 15 defects found in the first $m$ sessions of that site's P1 panel.

\section{Simulation Designs}
\label{app:sims}
All randomness uses NumPy's default generator (PCG64). Exact numbers depend on the order of draws, which we give below; a reimplementation with another order or generator will reproduce the tables up to Monte Carlo error.

\paragraph{Drawing a panel.} For a scenario with ceiling $c$ and detectability $G$, one replication draws $K$ uniforms $u_k$ (problem $k$ is findable if $u_k<c$), then $K$ detectabilities $p_k\sim G$ (none for S1, where $p_k=0.30$), sets $p_k=0$ for unfindable problems, and finally an $N\times K$ matrix of uniforms; session $i$ finds problem $k$ if its uniform is below $p_k$. Sessions are thus independent given $p_k$.

\paragraph{Model recovery and stopping rules (Section~\ref{sec:sim}).} $K=\simval{K}$, $N=\simval{N}$, \simval{reps} replications per scenario, one generator seeded with 20261028, scenarios run in the order S1--S4 and then the power study, all from the same stream. In each replication the three models are fitted to the column sums of the matrix and the completeness estimates are computed on its first $m\in\{3,5,10\}$ rows. Table~\ref{tab:stopping} gives the full results behind the numbers quoted in Section~\ref{sec:sim}.

\begin{table}[!htbp]
\centering\small
\caption{Bias (RMSE) of completeness estimated from found problems after $m$ sessions, \simval{reps} replications per scenario, $K=\simval{K}$.}
\label{tab:stopping}
\input{tables/sim_stopping.tex}
\end{table}

\paragraph{Comparing panels (Section~\ref{sec:design}).} Two panels test the same $K$ problems. One replication draws common $u_k\sim U(0,1)$ and common $p_k\sim\mathrm{Beta}(0.6,1.4)$; problem $k$ is findable for panel A if $u_k<0.75$ and for panel B if $u_k<0.90$ (so B reaches every problem A reaches), and each panel then draws its own $N\times K$ session matrix independently. The likelihood-ratio test compares separate M3 fits (6 parameters) with a null model in which the panels share $c$ but have their own $\mu$ and $\phi$ (5 parameters; Nelder--Mead from the mean of the two fitted ceilings and each panel's fitted $\mu,\phi$, at most 8000 iterations); it rejects when $2(\hat\ell_{\mathrm{sep}}-\hat\ell_0)>3.841$ ($\chi^2_1$, 5\%). McNemar's exact test counts the problems found by at least one session of A but none of B ($b$), and vice versa ($b'$), and computes the two-sided binomial $p$-value of $b$ under $\mathrm{Bin}(b+b',\tfrac12)$ ($p=1$ if $b+b'=0$); it rejects when $p<0.05$. Settings $N\in\{10,20,40\}$, $K\in\{60,120\}$, \simval{powreps} replications each; Table~\ref{tab:power} gives all results. The real-data comparisons of Section~\ref{sec:agents} use the same test on the defects found by each panel of the same site, pooled over the four sites.

\begin{table}[!htbp]
\centering\small
\caption{Power to detect a ceiling difference of 0.75 vs.\ 0.90 between two panels on the same problems, \simval{powreps} replications per setting, $\alpha=0.05$.}
\label{tab:power}
\input{tables/sim_power.tex}
\end{table}

\paragraph{Invisible-ceiling bias (Table~\ref{tab:ident}).} The prediction is $(1-c)\pi_m$ with $\pi_m=1-\mathrm{B}(\alpha,\beta+m)/\mathrm{B}(\alpha,\beta)$. The large-$K$ column uses $K=\idval{bigK}$ problems and \idval{bigreps} replications per scenario and $m$, drawing only $m$ sessions per replication from one generator seeded with 20261030, in the order S2, S3, S4 and, within each, $m=3,5,10$. The $K=\simval{K}$ column is the beta-binomial bias from Table~\ref{tab:stopping}.

\paragraph{Measuring the ceiling (Table~\ref{tab:cal}).} The grid has $2\times2\times4\times3=48$ cells: $c\in\{0.75,0.9\}$, $G\in\{\mathrm{Beta}(0.6,1.4),\mathrm{Beta}(0.2,1.8)\}$, $K\in\{30,60,120,240\}$, $N\in\{10,20,40\}$, enumerated in that nesting order (first $c$, last $N$). Each cell has its own generator, seeded from the $i$th child of \texttt{SeedSequence(20261030)} for the $i$th cell, and \calval{reps} replications, each drawn as above and fitted with M3 using all $K$ counts. We report the RMSE and bias of $\hat c$.

\paragraph{Cost.} Each analysis runs on a desktop CPU without special hardware: the model-recovery and power study took about 65 minutes on one core, and the calibration grid about 30 minutes on seven worker processes. The agent experiment of Section~\ref{sec:agents} is a set of API calls, not a training run: \agval{nsessions} sessions cost \$\agval{cost} in total and about two hours of wall-clock time with eight parallel workers.

\section{Software}
\label{app:software}
Python 3.12 (Store build), NumPy 2.5.5 and SciPy 1.18.1 (Nelder--Mead in \texttt{optimize.minimize}, the log-beta and log-gamma functions in \texttt{special}, and the exact binomial test in \texttt{stats}); Matplotlib 3.11 for the figures; Playwright 1.56 with its bundled Chromium 159 for the agent harness, the testbed verification and the checker study; axe-core \ckval{axe} from its npm release (integrity hash checked); and the DeepInfra OpenAI-compatible endpoint for the agent models, accessed with the \texttt{openai} Python client 3.66.

\end{document}

%% file: tables/testbed_numbers.tex
\newcommand{\tbval}[1]{\csname tb@#1\endcsname}
\expandafter\def\csname tb@defects\endcsname{60}
\expandafter\def\csname tb@sites\endcsname{4}
\expandafter\def\csname tb@tasks\endcsname{12}
\expandafter\def\csname tb@tasksper\endcsname{3}
\expandafter\def\csname tb@persite\endcsname{15}
\expandafter\def\csname tb@onpath\endcsname{46}
\expandafter\def\csname tb@wcag\endcsname{35}
\expandafter\def\csname tb@wcagcrit\endcsname{17}
\expandafter\def\csname tb@allpersonas\endcsname{43}
\expandafter\def\csname tb@personaspecific\endcsname{17}
\expandafter\def\csname tb@notdefault\endcsname{11}
\expandafter\def\csname tb@sha\endcsname{24783e22b4da78cb}
\expandafter\def\csname tb@shafull\endcsname{24783e22b4da78cb0ed3c4b405e7db5b10b99cbf14c2f6892cd2d06271207175}
\expandafter\def\csname tb@version\endcsname{1.0.0}
\expandafter\def\csname tb@maxsteps\endcsname{60}
\expandafter\def\csname tb@N\endcsname{40}
\expandafter\def\csname tb@ncontrol\endcsname{10}
\expandafter\def\csname tb@npanels\endcsname{4}
\expandafter\def\csname tb@seeded\endcsname{640}
\expandafter\def\csname tb@control\endcsname{40}
\expandafter\def\csname tb@total\endcsname{680}
\expandafter\def\csname tb@sessionsperpanel\endcsname{160}
\expandafter\def\csname tb@classA\endcsname{16}
\expandafter\def\csname tb@classN\endcsname{16}
\expandafter\def\csname tb@classF\endcsname{16}
\expandafter\def\csname tb@classC\endcsname{12}
\expandafter\def\csname tb@sev1\endcsname{16}
\expandafter\def\csname tb@sev2\endcsname{36}
\expandafter\def\csname tb@sev3\endcsname{8}
\expandafter\def\csname tb@siteshop\endcsname{15}
\expandafter\def\csname tb@siteforum\endcsname{15}
\expandafter\def\csname tb@sitebooking\endcsname{15}
\expandafter\def\csname tb@sitedashboard\endcsname{15}

%% file: tables/sim_numbers.tex
\newcommand{\simval}[1]{\csname sim@#1\endcsname}
\expandafter\def\csname sim@reps\endcsname{200}
\expandafter\def\csname sim@K\endcsname{60}
\expandafter\def\csname sim@N\endcsname{40}
\expandafter\def\csname sim@S1@aicM1\endcsname{97\%}
\expandafter\def\csname sim@S1@aicM2\endcsname{0\%}
\expandafter\def\csname sim@S1@aicM3\endcsname{3\%}
\expandafter\def\csname sim@S1@n90true\endcsname{7}
\expandafter\def\csname sim@S1@n90m1\endcsname{7}
\expandafter\def\csname sim@S1@unrm1\endcsname{0\%}
\expandafter\def\csname sim@S1@n90best\endcsname{7}
\expandafter\def\csname sim@S1@unrbest\endcsname{0\%}
\expandafter\def\csname sim@S1@chat\endcsname{1.00}
\expandafter\def\csname sim@S1@chatsd\endcsname{0.00}
\expandafter\def\csname sim@S1@naive@3@bias\endcsname{+0.19}
\expandafter\def\csname sim@S1@naive@3@rmse\endcsname{0.20}
\expandafter\def\csname sim@S1@naive@5@bias\endcsname{+0.06}
\expandafter\def\csname sim@S1@naive@5@rmse\endcsname{0.08}
\expandafter\def\csname sim@S1@naive@10@bias\endcsname{$-$0.00}
\expandafter\def\csname sim@S1@naive@10@rmse\endcsname{0.02}
\expandafter\def\csname sim@S1@lewis@3@bias\endcsname{$-$0.20}
\expandafter\def\csname sim@S1@lewis@3@rmse\endcsname{0.22}
\expandafter\def\csname sim@S1@lewis@5@bias\endcsname{$-$0.19}
\expandafter\def\csname sim@S1@lewis@5@rmse\endcsname{0.20}
\expandafter\def\csname sim@S1@lewis@10@bias\endcsname{$-$0.05}
\expandafter\def\csname sim@S1@lewis@10@rmse\endcsname{0.06}
\expandafter\def\csname sim@S1@betabinom@3@bias\endcsname{$-$0.15}
\expandafter\def\csname sim@S1@betabinom@3@rmse\endcsname{0.30}
\expandafter\def\csname sim@S1@betabinom@5@bias\endcsname{$-$0.06}
\expandafter\def\csname sim@S1@betabinom@5@rmse\endcsname{0.14}
\expandafter\def\csname sim@S1@betabinom@10@bias\endcsname{$-$0.01}
\expandafter\def\csname sim@S1@betabinom@10@rmse\endcsname{0.03}
\expandafter\def\csname sim@S2@aicM1\endcsname{0\%}
\expandafter\def\csname sim@S2@aicM2\endcsname{0\%}
\expandafter\def\csname sim@S2@aicM3\endcsname{100\%}
\expandafter\def\csname sim@S2@n90true\endcsname{56}
\expandafter\def\csname sim@S2@n90m1\endcsname{7}
\expandafter\def\csname sim@S2@unrm1\endcsname{0\%}
\expandafter\def\csname sim@S2@n90best\endcsname{56}
\expandafter\def\csname sim@S2@unrbest\endcsname{7\%}
\expandafter\def\csname sim@S2@chat\endcsname{0.97}
\expandafter\def\csname sim@S2@chatsd\endcsname{0.04}
\expandafter\def\csname sim@S2@naive@3@bias\endcsname{+0.39}
\expandafter\def\csname sim@S2@naive@3@rmse\endcsname{0.40}
\expandafter\def\csname sim@S2@naive@5@bias\endcsname{+0.33}
\expandafter\def\csname sim@S2@naive@5@rmse\endcsname{0.34}
\expandafter\def\csname sim@S2@naive@10@bias\endcsname{+0.25}
\expandafter\def\csname sim@S2@naive@10@rmse\endcsname{0.26}
\expandafter\def\csname sim@S2@lewis@3@bias\endcsname{+0.09}
\expandafter\def\csname sim@S2@lewis@3@rmse\endcsname{0.13}
\expandafter\def\csname sim@S2@lewis@5@bias\endcsname{+0.19}
\expandafter\def\csname sim@S2@lewis@5@rmse\endcsname{0.21}
\expandafter\def\csname sim@S2@lewis@10@bias\endcsname{+0.23}
\expandafter\def\csname sim@S2@lewis@10@rmse\endcsname{0.24}
\expandafter\def\csname sim@S2@betabinom@3@bias\endcsname{$-$0.04}
\expandafter\def\csname sim@S2@betabinom@3@rmse\endcsname{0.35}
\expandafter\def\csname sim@S2@betabinom@5@bias\endcsname{$-$0.05}
\expandafter\def\csname sim@S2@betabinom@5@rmse\endcsname{0.29}
\expandafter\def\csname sim@S2@betabinom@10@bias\endcsname{$-$0.04}
\expandafter\def\csname sim@S2@betabinom@10@rmse\endcsname{0.22}
\expandafter\def\csname sim@S3@aicM1\endcsname{0\%}
\expandafter\def\csname sim@S3@aicM2\endcsname{0\%}
\expandafter\def\csname sim@S3@aicM3\endcsname{100\%}
\expandafter\def\csname sim@S3@n90true\endcsname{unreachable}
\expandafter\def\csname sim@S3@n90m1\endcsname{10}
\expandafter\def\csname sim@S3@unrm1\endcsname{0\%}
\expandafter\def\csname sim@S3@n90best\endcsname{422}
\expandafter\def\csname sim@S3@unrbest\endcsname{96\%}
\expandafter\def\csname sim@S3@chat\endcsname{0.78}
\expandafter\def\csname sim@S3@chatsd\endcsname{0.10}
\expandafter\def\csname sim@S3@naive@3@bias\endcsname{+0.53}
\expandafter\def\csname sim@S3@naive@3@rmse\endcsname{0.53}
\expandafter\def\csname sim@S3@naive@5@bias\endcsname{+0.50}
\expandafter\def\csname sim@S3@naive@5@rmse\endcsname{0.50}
\expandafter\def\csname sim@S3@naive@10@bias\endcsname{+0.44}
\expandafter\def\csname sim@S3@naive@10@rmse\endcsname{0.45}
\expandafter\def\csname sim@S3@lewis@3@bias\endcsname{+0.23}
\expandafter\def\csname sim@S3@lewis@3@rmse\endcsname{0.25}
\expandafter\def\csname sim@S3@lewis@5@bias\endcsname{+0.35}
\expandafter\def\csname sim@S3@lewis@5@rmse\endcsname{0.37}
\expandafter\def\csname sim@S3@lewis@10@bias\endcsname{+0.42}
\expandafter\def\csname sim@S3@lewis@10@rmse\endcsname{0.42}
\expandafter\def\csname sim@S3@betabinom@3@bias\endcsname{+0.03}
\expandafter\def\csname sim@S3@betabinom@3@rmse\endcsname{0.39}
\expandafter\def\csname sim@S3@betabinom@5@bias\endcsname{+0.08}
\expandafter\def\csname sim@S3@betabinom@5@rmse\endcsname{0.34}
\expandafter\def\csname sim@S3@betabinom@10@bias\endcsname{+0.13}
\expandafter\def\csname sim@S3@betabinom@10@rmse\endcsname{0.26}
\expandafter\def\csname sim@S4@aicM1\endcsname{0\%}
\expandafter\def\csname sim@S4@aicM2\endcsname{0\%}
\expandafter\def\csname sim@S4@aicM3\endcsname{100\%}
\expandafter\def\csname sim@S4@n90true\endcsname{unreachable}
\expandafter\def\csname sim@S4@n90m1\endcsname{27}
\expandafter\def\csname sim@S4@unrm1\endcsname{0\%}
\expandafter\def\csname sim@S4@n90best\endcsname{unreachable}
\expandafter\def\csname sim@S4@unrbest\endcsname{100\%}
\expandafter\def\csname sim@S4@chat\endcsname{0.76}
\expandafter\def\csname sim@S4@chatsd\endcsname{0.21}
\expandafter\def\csname sim@S4@naive@3@bias\endcsname{+0.69}
\expandafter\def\csname sim@S4@naive@3@rmse\endcsname{0.69}
\expandafter\def\csname sim@S4@naive@5@bias\endcsname{+0.67}
\expandafter\def\csname sim@S4@naive@5@rmse\endcsname{0.67}
\expandafter\def\csname sim@S4@naive@10@bias\endcsname{+0.65}
\expandafter\def\csname sim@S4@naive@10@rmse\endcsname{0.65}
\expandafter\def\csname sim@S4@lewis@3@bias\endcsname{+0.32}
\expandafter\def\csname sim@S4@lewis@3@rmse\endcsname{0.34}
\expandafter\def\csname sim@S4@lewis@5@bias\endcsname{+0.42}
\expandafter\def\csname sim@S4@lewis@5@rmse\endcsname{0.44}
\expandafter\def\csname sim@S4@lewis@10@bias\endcsname{+0.55}
\expandafter\def\csname sim@S4@lewis@10@rmse\endcsname{0.56}
\expandafter\def\csname sim@S4@betabinom@3@bias\endcsname{+0.21}
\expandafter\def\csname sim@S4@betabinom@3@rmse\endcsname{0.38}
\expandafter\def\csname sim@S4@betabinom@5@bias\endcsname{+0.18}
\expandafter\def\csname sim@S4@betabinom@5@rmse\endcsname{0.38}
\expandafter\def\csname sim@S4@betabinom@10@bias\endcsname{+0.13}
\expandafter\def\csname sim@S4@betabinom@10@rmse\endcsname{0.37}
\expandafter\def\csname sim@pow@10@60@lrt\endcsname{0.06}
\expandafter\def\csname sim@pow@10@60@mcn\endcsname{0.33}
\expandafter\def\csname sim@pow@10@120@lrt\endcsname{0.07}
\expandafter\def\csname sim@pow@10@120@mcn\endcsname{0.64}
\expandafter\def\csname sim@pow@20@60@lrt\endcsname{0.07}
\expandafter\def\csname sim@pow@20@60@mcn\endcsname{0.52}
\expandafter\def\csname sim@pow@20@120@lrt\endcsname{0.12}
\expandafter\def\csname sim@pow@20@120@mcn\endcsname{0.81}
\expandafter\def\csname sim@pow@40@60@lrt\endcsname{0.09}
\expandafter\def\csname sim@pow@40@60@mcn\endcsname{0.52}
\expandafter\def\csname sim@pow@40@120@lrt\endcsname{0.25}
\expandafter\def\csname sim@pow@40@120@mcn\endcsname{0.90}
\expandafter\def\csname sim@powreps\endcsname{200}

%% file: tables/ident_numbers.tex
\newcommand{\idval}[1]{\csname id@#1\endcsname}
\expandafter\def\csname id@bigK\endcsname{5000}
\expandafter\def\csname id@bigreps\endcsname{40}
\expandafter\def\csname id@S2@3@pred\endcsname{+0.00}
\expandafter\def\csname id@S2@3@sim\endcsname{$-$0.04}
\expandafter\def\csname id@S2@3@big\endcsname{$-$0.01}
\expandafter\def\csname id@S2@3@pi\endcsname{0.52}
\expandafter\def\csname id@S2@5@pred\endcsname{+0.00}
\expandafter\def\csname id@S2@5@sim\endcsname{$-$0.05}
\expandafter\def\csname id@S2@5@big\endcsname{+0.00}
\expandafter\def\csname id@S2@5@pi\endcsname{0.62}
\expandafter\def\csname id@S2@10@pred\endcsname{+0.00}
\expandafter\def\csname id@S2@10@sim\endcsname{$-$0.04}
\expandafter\def\csname id@S2@10@big\endcsname{+0.00}
\expandafter\def\csname id@S2@10@pi\endcsname{0.74}
\expandafter\def\csname id@S3@3@pred\endcsname{+0.13}
\expandafter\def\csname id@S3@3@sim\endcsname{+0.03}
\expandafter\def\csname id@S3@3@big\endcsname{+0.10}
\expandafter\def\csname id@S3@3@pi\endcsname{0.52}
\expandafter\def\csname id@S3@5@pred\endcsname{+0.16}
\expandafter\def\csname id@S3@5@sim\endcsname{+0.08}
\expandafter\def\csname id@S3@5@big\endcsname{+0.15}
\expandafter\def\csname id@S3@5@pi\endcsname{0.62}
\expandafter\def\csname id@S3@10@pred\endcsname{+0.18}
\expandafter\def\csname id@S3@10@sim\endcsname{+0.13}
\expandafter\def\csname id@S3@10@big\endcsname{+0.18}
\expandafter\def\csname id@S3@10@pi\endcsname{0.74}
\expandafter\def\csname id@S4@3@pred\endcsname{+0.02}
\expandafter\def\csname id@S4@3@sim\endcsname{+0.21}
\expandafter\def\csname id@S4@3@big\endcsname{$-$0.03}
\expandafter\def\csname id@S4@3@pi\endcsname{0.20}
\expandafter\def\csname id@S4@5@pred\endcsname{+0.03}
\expandafter\def\csname id@S4@5@sim\endcsname{+0.18}
\expandafter\def\csname id@S4@5@big\endcsname{+0.02}
\expandafter\def\csname id@S4@5@pi\endcsname{0.26}
\expandafter\def\csname id@S4@10@pred\endcsname{+0.03}
\expandafter\def\csname id@S4@10@sim\endcsname{+0.13}
\expandafter\def\csname id@S4@10@big\endcsname{+0.02}
\expandafter\def\csname id@S4@10@pi\endcsname{0.34}

%% file: tables/calibration_numbers.tex
\newcommand{\calval}[1]{\csname cal@#1\endcsname}
\expandafter\def\csname cal@reps\endcsname{100}
\expandafter\def\csname cal@75@moderate@30@40@rmse\endcsname{0.14}
\expandafter\def\csname cal@75@moderate@30@40@bias\endcsname{+0.01}
\expandafter\def\csname cal@75@moderate@30@40@within\endcsname{30\%}
\expandafter\def\csname cal@75@moderate@60@40@rmse\endcsname{0.12}
\expandafter\def\csname cal@75@moderate@60@40@bias\endcsname{+0.03}
\expandafter\def\csname cal@75@moderate@60@40@within\endcsname{33\%}
\expandafter\def\csname cal@75@moderate@30@20@rmse\endcsname{0.16}
\expandafter\def\csname cal@75@moderate@30@20@bias\endcsname{+0.04}
\expandafter\def\csname cal@75@moderate@30@20@within\endcsname{24\%}
\expandafter\def\csname cal@75@moderate@60@20@rmse\endcsname{0.13}
\expandafter\def\csname cal@75@moderate@60@20@bias\endcsname{+0.02}
\expandafter\def\csname cal@75@moderate@60@20@within\endcsname{35\%}
\expandafter\def\csname cal@75@moderate@30@10@rmse\endcsname{0.20}
\expandafter\def\csname cal@75@moderate@30@10@bias\endcsname{$-$0.01}
\expandafter\def\csname cal@75@moderate@30@10@within\endcsname{9\%}
\expandafter\def\csname cal@75@moderate@60@10@rmse\endcsname{0.16}
\expandafter\def\csname cal@75@moderate@60@10@bias\endcsname{+0.04}
\expandafter\def\csname cal@75@moderate@60@10@within\endcsname{22\%}
\expandafter\def\csname cal@75@moderate@120@10@rmse\endcsname{0.14}
\expandafter\def\csname cal@75@moderate@120@10@bias\endcsname{+0.03}
\expandafter\def\csname cal@75@moderate@120@10@within\endcsname{24\%}
\expandafter\def\csname cal@75@moderate@120@20@rmse\endcsname{0.11}
\expandafter\def\csname cal@75@moderate@120@20@bias\endcsname{+0.02}
\expandafter\def\csname cal@75@moderate@120@20@within\endcsname{37\%}
\expandafter\def\csname cal@75@moderate@120@40@rmse\endcsname{0.07}
\expandafter\def\csname cal@75@moderate@120@40@bias\endcsname{+0.00}
\expandafter\def\csname cal@75@moderate@120@40@within\endcsname{49\%}
\expandafter\def\csname cal@75@rare@30@10@rmse\endcsname{0.38}
\expandafter\def\csname cal@75@rare@30@10@bias\endcsname{$-$0.18}
\expandafter\def\csname cal@75@rare@30@10@within\endcsname{3\%}
\expandafter\def\csname cal@75@rare@30@20@rmse\endcsname{0.33}
\expandafter\def\csname cal@75@rare@30@20@bias\endcsname{$-$0.11}
\expandafter\def\csname cal@75@rare@30@20@within\endcsname{3\%}
\expandafter\def\csname cal@75@moderate@240@20@rmse\endcsname{0.06}
\expandafter\def\csname cal@75@moderate@240@20@bias\endcsname{+0.00}
\expandafter\def\csname cal@75@moderate@240@20@within\endcsname{58\%}
\expandafter\def\csname cal@75@moderate@240@10@rmse\endcsname{0.11}
\expandafter\def\csname cal@75@moderate@240@10@bias\endcsname{+0.02}
\expandafter\def\csname cal@75@moderate@240@10@within\endcsname{42\%}
\expandafter\def\csname cal@75@moderate@240@40@rmse\endcsname{0.06}
\expandafter\def\csname cal@75@moderate@240@40@bias\endcsname{+0.00}
\expandafter\def\csname cal@75@moderate@240@40@within\endcsname{65\%}
\expandafter\def\csname cal@75@rare@30@40@rmse\endcsname{0.29}
\expandafter\def\csname cal@75@rare@30@40@bias\endcsname{$-$0.09}
\expandafter\def\csname cal@75@rare@30@40@within\endcsname{4\%}
\expandafter\def\csname cal@75@rare@60@10@rmse\endcsname{0.33}
\expandafter\def\csname cal@75@rare@60@10@bias\endcsname{$-$0.08}
\expandafter\def\csname cal@75@rare@60@10@within\endcsname{4\%}
\expandafter\def\csname cal@75@rare@60@20@rmse\endcsname{0.28}
\expandafter\def\csname cal@75@rare@60@20@bias\endcsname{$-$0.11}
\expandafter\def\csname cal@75@rare@60@20@within\endcsname{6\%}
\expandafter\def\csname cal@75@rare@60@40@rmse\endcsname{0.24}
\expandafter\def\csname cal@75@rare@60@40@bias\endcsname{$-$0.05}
\expandafter\def\csname cal@75@rare@60@40@within\endcsname{10\%}
\expandafter\def\csname cal@75@rare@120@10@rmse\endcsname{0.31}
\expandafter\def\csname cal@75@rare@120@10@bias\endcsname{$-$0.11}
\expandafter\def\csname cal@75@rare@120@10@within\endcsname{3\%}
\expandafter\def\csname cal@75@rare@120@20@rmse\endcsname{0.24}
\expandafter\def\csname cal@75@rare@120@20@bias\endcsname{$-$0.01}
\expandafter\def\csname cal@75@rare@120@20@within\endcsname{10\%}
\expandafter\def\csname cal@75@rare@120@40@rmse\endcsname{0.21}
\expandafter\def\csname cal@75@rare@120@40@bias\endcsname{$-$0.02}
\expandafter\def\csname cal@75@rare@120@40@within\endcsname{9\%}
\expandafter\def\csname cal@90@moderate@30@10@rmse\endcsname{0.16}
\expandafter\def\csname cal@90@moderate@30@10@bias\endcsname{$-$0.05}
\expandafter\def\csname cal@90@moderate@30@10@within\endcsname{14\%}
\expandafter\def\csname cal@90@moderate@30@20@rmse\endcsname{0.12}
\expandafter\def\csname cal@90@moderate@30@20@bias\endcsname{$-$0.03}
\expandafter\def\csname cal@90@moderate@30@20@within\endcsname{16\%}
\expandafter\def\csname cal@90@moderate@30@40@rmse\endcsname{0.09}
\expandafter\def\csname cal@90@moderate@30@40@bias\endcsname{$-$0.01}
\expandafter\def\csname cal@90@moderate@30@40@within\endcsname{34\%}
\expandafter\def\csname cal@75@rare@240@10@rmse\endcsname{0.26}
\expandafter\def\csname cal@75@rare@240@10@bias\endcsname{$-$0.04}
\expandafter\def\csname cal@75@rare@240@10@within\endcsname{4\%}
\expandafter\def\csname cal@90@moderate@60@10@rmse\endcsname{0.12}
\expandafter\def\csname cal@90@moderate@60@10@bias\endcsname{$-$0.02}
\expandafter\def\csname cal@90@moderate@60@10@within\endcsname{18\%}
\expandafter\def\csname cal@75@rare@240@20@rmse\endcsname{0.23}
\expandafter\def\csname cal@75@rare@240@20@bias\endcsname{$-$0.01}
\expandafter\def\csname cal@75@rare@240@20@within\endcsname{9\%}
\expandafter\def\csname cal@75@rare@240@40@rmse\endcsname{0.21}
\expandafter\def\csname cal@75@rare@240@40@bias\endcsname{+0.04}
\expandafter\def\csname cal@75@rare@240@40@within\endcsname{8\%}
\expandafter\def\csname cal@90@moderate@60@20@rmse\endcsname{0.09}
\expandafter\def\csname cal@90@moderate@60@20@bias\endcsname{$-$0.00}
\expandafter\def\csname cal@90@moderate@60@20@within\endcsname{35\%}
\expandafter\def\csname cal@90@moderate@60@40@rmse\endcsname{0.07}
\expandafter\def\csname cal@90@moderate@60@40@bias\endcsname{$-$0.01}
\expandafter\def\csname cal@90@moderate@60@40@within\endcsname{47\%}
\expandafter\def\csname cal@90@moderate@120@10@rmse\endcsname{0.09}
\expandafter\def\csname cal@90@moderate@120@10@bias\endcsname{$-$0.00}
\expandafter\def\csname cal@90@moderate@120@10@within\endcsname{27\%}
\expandafter\def\csname cal@90@moderate@120@20@rmse\endcsname{0.08}
\expandafter\def\csname cal@90@moderate@120@20@bias\endcsname{+0.00}
\expandafter\def\csname cal@90@moderate@120@20@within\endcsname{32\%}
\expandafter\def\csname cal@90@moderate@120@40@rmse\endcsname{0.06}
\expandafter\def\csname cal@90@moderate@120@40@bias\endcsname{$-$0.01}
\expandafter\def\csname cal@90@moderate@120@40@within\endcsname{57\%}
\expandafter\def\csname cal@90@moderate@240@20@rmse\endcsname{0.06}
\expandafter\def\csname cal@90@moderate@240@20@bias\endcsname{+0.00}
\expandafter\def\csname cal@90@moderate@240@20@within\endcsname{45\%}
\expandafter\def\csname cal@90@moderate@240@10@rmse\endcsname{0.08}
\expandafter\def\csname cal@90@moderate@240@10@bias\endcsname{$-$0.00}
\expandafter\def\csname cal@90@moderate@240@10@within\endcsname{37\%}
\expandafter\def\csname cal@90@rare@30@10@rmse\endcsname{0.43}
\expandafter\def\csname cal@90@rare@30@10@bias\endcsname{$-$0.30}
\expandafter\def\csname cal@90@rare@30@10@within\endcsname{0\%}
\expandafter\def\csname cal@90@rare@30@20@rmse\endcsname{0.30}
\expandafter\def\csname cal@90@rare@30@20@bias\endcsname{$-$0.16}
\expandafter\def\csname cal@90@rare@30@20@within\endcsname{1\%}
\expandafter\def\csname cal@90@rare@30@40@rmse\endcsname{0.28}
\expandafter\def\csname cal@90@rare@30@40@bias\endcsname{$-$0.15}
\expandafter\def\csname cal@90@rare@30@40@within\endcsname{1\%}
\expandafter\def\csname cal@90@moderate@240@40@rmse\endcsname{0.04}
\expandafter\def\csname cal@90@moderate@240@40@bias\endcsname{+0.00}
\expandafter\def\csname cal@90@moderate@240@40@within\endcsname{73\%}
\expandafter\def\csname cal@90@rare@60@10@rmse\endcsname{0.37}
\expandafter\def\csname cal@90@rare@60@10@bias\endcsname{$-$0.24}
\expandafter\def\csname cal@90@rare@60@10@within\endcsname{3\%}
\expandafter\def\csname cal@90@rare@60@20@rmse\endcsname{0.30}
\expandafter\def\csname cal@90@rare@60@20@bias\endcsname{$-$0.17}
\expandafter\def\csname cal@90@rare@60@20@within\endcsname{4\%}
\expandafter\def\csname cal@90@rare@60@40@rmse\endcsname{0.24}
\expandafter\def\csname cal@90@rare@60@40@bias\endcsname{$-$0.10}
\expandafter\def\csname cal@90@rare@60@40@within\endcsname{6\%}
\expandafter\def\csname cal@90@rare@120@10@rmse\endcsname{0.29}
\expandafter\def\csname cal@90@rare@120@10@bias\endcsname{$-$0.17}
\expandafter\def\csname cal@90@rare@120@10@within\endcsname{5\%}
\expandafter\def\csname cal@90@rare@120@20@rmse\endcsname{0.23}
\expandafter\def\csname cal@90@rare@120@20@bias\endcsname{$-$0.10}
\expandafter\def\csname cal@90@rare@120@20@within\endcsname{12\%}
\expandafter\def\csname cal@90@rare@120@40@rmse\endcsname{0.18}
\expandafter\def\csname cal@90@rare@120@40@bias\endcsname{$-$0.06}
\expandafter\def\csname cal@90@rare@120@40@within\endcsname{6\%}
\expandafter\def\csname cal@90@rare@240@10@rmse\endcsname{0.24}
\expandafter\def\csname cal@90@rare@240@10@bias\endcsname{$-$0.10}
\expandafter\def\csname cal@90@rare@240@10@within\endcsname{3\%}
\expandafter\def\csname cal@90@rare@240@20@rmse\endcsname{0.17}
\expandafter\def\csname cal@90@rare@240@20@bias\endcsname{$-$0.02}
\expandafter\def\csname cal@90@rare@240@20@within\endcsname{9\%}
\expandafter\def\csname cal@90@rare@240@40@rmse\endcsname{0.16}
\expandafter\def\csname cal@90@rare@240@40@bias\endcsname{$-$0.04}
\expandafter\def\csname cal@90@rare@240@40@within\endcsname{10\%}
\expandafter\def\csname cal@75@moderate@10@kmin\endcsname{$>$240}
\expandafter\def\csname cal@75@moderate@20@kmin\endcsname{$>$240}
\expandafter\def\csname cal@75@moderate@40@kmin\endcsname{$>$240}
\expandafter\def\csname cal@75@rare@10@kmin\endcsname{$>$240}
\expandafter\def\csname cal@75@rare@20@kmin\endcsname{$>$240}
\expandafter\def\csname cal@75@rare@40@kmin\endcsname{$>$240}
\expandafter\def\csname cal@90@moderate@10@kmin\endcsname{$>$240}
\expandafter\def\csname cal@90@moderate@20@kmin\endcsname{$>$240}
\expandafter\def\csname cal@90@moderate@40@kmin\endcsname{240}
\expandafter\def\csname cal@90@rare@10@kmin\endcsname{$>$240}
\expandafter\def\csname cal@90@rare@20@kmin\endcsname{$>$240}
\expandafter\def\csname cal@90@rare@40@kmin\endcsname{$>$240}

%% file: tables/checker_numbers.tex
\newcommand{\ckval}[1]{\csname ck@#1\endcsname}
\expandafter\def\csname ck@axe\endcsname{4.14.0}
\expandafter\def\csname ck@pages\endcsname{21}
\expandafter\def\csname ck@nondet\endcsname{0}
\expandafter\def\csname ck@n\endcsname{60}
\expandafter\def\csname ck@det\endcsname{6}
\expandafter\def\csname ck@detpct\endcsname{10\%}
\expandafter\def\csname ck@detwcag\endcsname{4}
\expandafter\def\csname ck@review\endcsname{1}
\expandafter\def\csname ck@wcagtied\endcsname{35}
\expandafter\def\csname ck@detoftied\endcsname{6}
\expandafter\def\csname ck@onpath\endcsname{46}
\expandafter\def\csname ck@notdet\endcsname{54}
\expandafter\def\csname ck@notdetonpath\endcsname{40}
\expandafter\def\csname ck@notdetsev3\endcsname{7}
\expandafter\def\csname ck@sev3\endcsname{8}
\expandafter\def\csname ck@rules\endcsname{5}
\expandafter\def\csname ck@on\endcsname{4}
\expandafter\def\csname ck@offtarget\endcsname{2}
\expandafter\def\csname ck@ontied\endcsname{4}
\expandafter\def\csname ck@missed\endcsname{56}
\expandafter\def\csname ck@missedtied\endcsname{31}
\expandafter\def\csname ck@missedsev3\endcsname{8}
\expandafter\def\csname ck@missedpersona\endcsname{13}
\expandafter\def\csname ck@persona\endcsname{17}
\expandafter\def\csname ck@onpct\endcsname{7\%}
\expandafter\def\csname ck@detoftiedpct\endcsname{17\%}
\expandafter\def\csname ck@detA\endcsname{6}
\expandafter\def\csname ck@nA\endcsname{16}
\expandafter\def\csname ck@onA\endcsname{4}
\expandafter\def\csname ck@detN\endcsname{0}
\expandafter\def\csname ck@nN\endcsname{16}
\expandafter\def\csname ck@onN\endcsname{0}
\expandafter\def\csname ck@detF\endcsname{0}
\expandafter\def\csname ck@nF\endcsname{16}
\expandafter\def\csname ck@onF\endcsname{0}
\expandafter\def\csname ck@detC\endcsname{0}
\expandafter\def\csname ck@nC\endcsname{12}
\expandafter\def\csname ck@onC\endcsname{0}

%% file: tables/agents_numbers.tex
\newcommand{\agval}[1]{\csname ag@#1\endcsname}
\expandafter\def\csname ag@nsessions\endcsname{174}
\expandafter\def\csname ag@nseeded\endcsname{158}
\expandafter\def\csname ag@ncontrol\endcsname{16}
\expandafter\def\csname ag@cost\endcsname{11.87}
\expandafter\def\csname ag@costdefect\endcsname{0.46}
\expandafter\def\csname ag@foundall\endcsname{26}
\expandafter\def\csname ag@foundaxe\endcsname{25}
\expandafter\def\csname ag@unionaxe\endcsname{29}
\expandafter\def\csname ag@prec\endcsname{86\%}
\expandafter\def\csname ag@ctrlreports\endcsname{5}
\expandafter\def\csname ag@ctrliss\endcsname{3}
\expandafter\def\csname ag@ctrlfalse\endcsname{1}
\expandafter\def\csname ag@reports\endcsname{450}
\expandafter\def\csname ag@p1found\endcsname{15}
\expandafter\def\csname ag@p2found\endcsname{17}
\expandafter\def\csname ag@p3found\endcsname{21}
\expandafter\def\csname ag@p4found\endcsname{14}
\expandafter\def\csname ag@p1cost\endcsname{1.25}
\expandafter\def\csname ag@p4cost\endcsname{6.51}
\expandafter\def\csname ag@p4qwen\endcsname{6.20}
\expandafter\def\csname ag@p1d10\endcsname{25\%}
\expandafter\def\csname ag@p3d10\endcsname{35\%}
\expandafter\def\csname ag@naivebias\endcsname{+0.74}
\expandafter\def\csname ag@lewisbias3\endcsname{0.55}
\expandafter\def\csname ag@naivebias3\endcsname{0.78}
\expandafter\def\csname ag@bbias3\endcsname{0.07}
\expandafter\def\csname ag@brmse3\endcsname{0.47}
\expandafter\def\csname ag@bbias10\endcsname{0.24}
\expandafter\def\csname ag@brmse10\endcsname{0.63}
\expandafter\def\csname ag@mcnp\endcsname{0.146}
\expandafter\def\csname ag@truth3\endcsname{18\%}
\expandafter\def\csname ag@truth10\endcsname{25\%}
\expandafter\def\csname ag@tasks\endcsname{65\%}
\expandafter\def\csname ag@tasks3\endcsname{37\%}
\expandafter\def\csname ag@tasks4\endcsname{22\%}
\expandafter\def\csname ag@shopfound\endcsname{6}
\expandafter\def\csname ag@shopd10\endcsname{40\%}
\expandafter\def\csname ag@shopbest\endcsname{M3}
\expandafter\def\csname ag@shopchat\endcsname{--}
\expandafter\def\csname ag@shopn90m1\endcsname{10}
\expandafter\def\csname ag@shopn90best\endcsname{unr.}
\expandafter\def\csname ag@forumfound\endcsname{3}
\expandafter\def\csname ag@forumd10\endcsname{20\%}
\expandafter\def\csname ag@forumbest\endcsname{M2}
\expandafter\def\csname ag@forumchat\endcsname{.20}
\expandafter\def\csname ag@forumn90m1\endcsname{31}
\expandafter\def\csname ag@forumn90best\endcsname{unr.}
\expandafter\def\csname ag@bookingfound\endcsname{2}
\expandafter\def\csname ag@bookingd10\endcsname{13\%}
\expandafter\def\csname ag@bookingbest\endcsname{M2}
\expandafter\def\csname ag@bookingchat\endcsname{.13}
\expandafter\def\csname ag@bookingn90m1\endcsname{21}
\expandafter\def\csname ag@bookingn90best\endcsname{unr.}
\expandafter\def\csname ag@dashboardfound\endcsname{4}
\expandafter\def\csname ag@dashboardd10\endcsname{27\%}
\expandafter\def\csname ag@dashboardbest\endcsname{M3}
\expandafter\def\csname ag@dashboardchat\endcsname{--}
\expandafter\def\csname ag@dashboardn90m1\endcsname{22}
\expandafter\def\csname ag@dashboardn90best\endcsname{unr.}

%% file: tables/identifiability.tex
\setlength{\tabcolsep}{4pt}
\begin{tabular}{lcccccccccc}
\toprule
 & & \multicolumn{3}{c}{$m=3$} & \multicolumn{3}{c}{$m=5$} & \multicolumn{3}{c}{$m=10$} \\
\cmidrule(lr){3-5}\cmidrule(lr){6-8}\cmidrule(lr){9-11}
 & $c$ & $(1-c)\pi_m$ & $K{=}5000$ & $K{=}60$ & $(1-c)\pi_m$ & $K{=}5000$ & $K{=}60$ & $(1-c)\pi_m$ & $K{=}5000$ & $K{=}60$ \\
\midrule
S2 & 1.00 & +0.00 & $-$0.01 & $-$0.04 & +0.00 & +0.00 & $-$0.05 & +0.00 & +0.00 & $-$0.04 \\
S3 & 0.75 & +0.13 & +0.10 & +0.03 & +0.16 & +0.15 & +0.08 & +0.18 & +0.18 & +0.13 \\
S4 & 0.90 & +0.02 & $-$0.03 & +0.21 & +0.03 & +0.02 & +0.18 & +0.03 & +0.02 & +0.13 \\
\bottomrule
\end{tabular}

%% file: tables/sim_models.tex
\begin{tabular}{llcccccc}
\toprule
 & Truth & AIC picks M1/M2/M3 & $n_{90}$ true & $n_{90}$ M1 & $n_{90}$ AIC-best & $c$ true & $\hat c$ M3 (SD) \\
\midrule
S1 & $p_k=0.30$, $c=1$ & 97\% / 0\% / 3\% & 7 & 7 & 7 & 1.00 & 1.00 (0.00) \\
S2 & $p_k\sim\mathrm{Beta}(0.6,1.4)$, $c=1$ & 0\% / 0\% / 100\% & 56 & 7 & 56 (7\% unr.) & 1.00 & 0.97 (0.04) \\
S3 & $p_k\sim\mathrm{Beta}(0.6,1.4)$, $c=0.75$ & 0\% / 0\% / 100\% & unreach. & 10 & 422 (96\% unr.) & 0.75 & 0.78 (0.10) \\
S4 & $p_k\sim\mathrm{Beta}(0.2,1.8)$, $c=0.9$ & 0\% / 0\% / 100\% & unreach. & 27 & unreach. & 0.90 & 0.76 (0.21) \\
\bottomrule
\end{tabular}

%% file: tables/calibration.tex
\setlength{\tabcolsep}{3.5pt}
\begin{tabular}{llcccccccccccc}
\toprule
 & & \multicolumn{4}{c}{$N=10$ sessions} & \multicolumn{4}{c}{$N=20$ sessions} & \multicolumn{4}{c}{$N=40$ sessions} \\
\cmidrule(lr){3-6}\cmidrule(lr){7-10}\cmidrule(lr){11-14}
Detectability & $c$ & 30 & 60 & 120 & 240 & 30 & 60 & 120 & 240 & 30 & 60 & 120 & 240 \\
\midrule
moderate & 0.75 & 0.20 & 0.16 & 0.14 & 0.11 & 0.16 & 0.13 & 0.11 & 0.06 & 0.14 & 0.12 & 0.07 & 0.06 \\
moderate & 0.90 & 0.16 & 0.12 & 0.09 & 0.08 & 0.12 & 0.09 & 0.08 & 0.06 & 0.09 & 0.07 & 0.06 & 0.04 \\
rare & 0.75 & 0.38 & 0.33 & 0.31 & 0.26 & 0.33 & 0.28 & 0.24 & 0.23 & 0.29 & 0.24 & 0.21 & 0.21 \\
rare & 0.90 & 0.43 & 0.37 & 0.29 & 0.24 & 0.30 & 0.30 & 0.23 & 0.17 & 0.28 & 0.24 & 0.18 & 0.16 \\
\bottomrule
\end{tabular}

%% file: tables/testbed_classes.tex
\setlength{\tabcolsep}{4pt}
\begin{tabular}{lccccc}
\toprule
Class & Defects & Severity 1/2/3 & On task path & WCAG-tied & Persona-specific \\
\midrule
Accessibility & 16 & 5/8/3 & 13 & 16 & 16 \\
Navigation and flow & 16 & 5/11/0 & 12 & 3 & 0 \\
Feedback and error handling & 16 & 2/10/4 & 11 & 13 & 0 \\
Content and clarity & 12 & 4/7/1 & 10 & 3 & 1 \\
\midrule
All & 60 & 16/36/8 & 46 & 35 & 17 \\
\bottomrule
\end{tabular}

%% file: tables/checker_classes.tex
\begin{tabular}{lcccc}
\toprule
Class & Defects & Any rule flagged & Defect found & Found / WCAG-tied \\
\midrule
Accessibility & 16 & 6 & 4 & 4 / 16 \\
Navigation and flow & 16 & 0 & 0 & 0 / 3 \\
Feedback and error handling & 16 & 0 & 0 & 0 / 13 \\
Content and clarity & 12 & 0 & 0 & 0 / 3 \\
\midrule
All & 60 & 6 & 4 & 4 / 35 \\
\bottomrule
\end{tabular}

%% file: tables/agents_sessions.tex
\begin{tabular}{lrrrrrrr}
\toprule
Panel & Sess. & fin./lim./NA & tasks ok & reports & defects & false \\
\midrule
P1 identical & 40 & 40/0/0 & 65\% & 81 & 15 & 1  \\
P2 instructions & 40 & 40/0/0 & 65\% & 88 & 17 & 0 \\
P3 personas & 40 & 24/16/0 & 37\% & 97 & 21 & 6 \\
P4 models & 38 & 14/22/2 & 22\% & 184 & 14 & 4 \\
C control (clean) & 16 & 9/7/0 & 65\% & 5 & 1 & 3 \\
\bottomrule
\end{tabular}

%% file: tables/agents_e1.tex
\begin{tabular}{lrllccc}
\toprule
Site & found & $D(10)$ & AIC & $\hat c$ & \multicolumn{2}{c}{$n_{90}$} \\
\cmidrule(lr){6-7}
& of 15 & observed & model & fitted & M1 & AIC \\
\midrule
Shop & 6/15 & 40\% & M3 & -- & 10 & unr. \\
Forum & 3/15 & 20\% & M2 & 0.20 & 31 & unr. \\
Booking & 2/15 & 13\% & M2 & 0.13 & 21 & unr. \\
Dashboard & 4/15 & 27\% & M3 & -- & 22 & unr. \\
\midrule
pooled & 15/60 & 25\% & -- & -- & -- & -- \\
\bottomrule
\end{tabular}

%% file: tables/agents_mcnemar.tex
\begin{tabular}{lccccc}
\toprule
Comparison & \multicolumn{2}{c}{defects found} & \multicolumn{2}{c}{discordant} & \\
\cmidrule(lr){2-3}\cmidrule(lr){4-5}
& A & B & $b$ & $b'$ & $p$ \\
\midrule
P1 vs.\ P2 & 15 & 17 & 0 & 2 & 0.500 \\
P1 vs.\ P3 & 15 & 21 & 3 & 9 & 0.146 \\
P1 vs.\ P4 & 15 & 14 & 4 & 3 & -- \\
P2 vs.\ P3 & 17 & 21 & 3 & 7 & 0.344 \\
\bottomrule
\end{tabular}

%% file: tables/agents_classes.tex
\begin{tabular}{lrrrrrr}
\toprule
Panel & A & N & F & C & total & of \\
\midrule
P1 & 0 & 4 & 7 & 4 & 15 & 60 \\
P2 & 1 & 5 & 7 & 4 & 17 & 60 \\
P3 & 4 & 4 & 7 & 6 & 21 & 60 \\
P4 & 0 & 6 & 5 & 3 & 14 & 60 \\
all agents & 4 & 7 & 8 & 7 & 26 & 60 \\
axe-core & 4 & 0 & 0 & 0 & 4 & 60 \\
\midrule
planted & 16 & 16 & 16 & 12 & 60 & 60 \\
\bottomrule
\end{tabular}

%% file: tables/agents_e4.tex
\begin{tabular}{cccccc}
\toprule
& & \multicolumn{3}{c}{bias (RMSE) of completeness estimate} \\
\cmidrule(lr){3-5}
$m$ & true & naive & Lewis & beta-bin. \\
\midrule
$m=3$ & 18\% & +0.78 (0.78) & +0.55 (0.58) & +0.07 (0.47) \\
$m=5$ & 22\% & +0.76 (0.76) & +0.64 (0.65) & +0.03 (0.49) \\
$m=10$ & 25\% & +0.74 (0.75) & +0.73 (0.74) & +0.24 (0.63) \\
\bottomrule
\end{tabular}

%% file: tables/defect_list_full.tex
\begin{longtable}{@{}lccclc>{\raggedright\arraybackslash}p{0.39\linewidth}@{}}
\caption{Summary of the PlantedUX defects.}\label{tab:defectlist}\\
\toprule
ID & Sev. & WCAG & Path & Personas & axe & Defect \\
\midrule
\endfirsthead
\toprule
ID & Sev. & WCAG & Path & Personas & axe & Defect \\
\midrule
\endhead
\multicolumn{7}{l}{\textit{Fernleaf Home} (shop)} \\
SHP-A1 & 1 & 1.1.1 & yes & SR & found & Product images have no text alternative \\
SHP-A2 & 3 & 2.1.1, 4.1.2 & yes & K, SR & -- & Quantity controls are not buttons \\
SHP-A3 & 2 & 1.3.1, 3.3.2 & yes & SR, D, LV & -- & Checkout fields use placeholders instead of labels \\
SHP-A4 & 2 & 1.4.3 & yes & D, LV & found & Low-contrast prices and primary buttons \\
SHP-N1 & 2 & -- & yes & all & -- & No basket link on product pages \\
SHP-N2 & 1 & -- & no & all & -- & Breadcrumb category link goes nowhere \\
SHP-N3 & 1 & -- & no & all & -- & `Back to basket' goes to the home page \\
SHP-N4 & 2 & 2.1.1 & yes & all & -- & Discount code field hidden behind plain text \\
SHP-F1 & 2 & 4.1.3 & yes & all & -- & No confirmation after adding to basket \\
SHP-F2 & 2 & 3.3.1 & no & all & -- & Generic checkout error message \\
SHP-F3 & 2 & 3.3.1 & yes & all & -- & Invalid discount code is silently ignored \\
SHP-F4 & 1 & 4.1.3 & yes & all & -- & No progress indication while placing order \\
SHP-C1 & 2 & -- & yes & all & -- & Delivery options not described \\
SHP-C2 & 2 & -- & yes & all & -- & VAT added only at checkout \\
SHP-C3 & 1 & 2.4.4 & no & SR, D & -- & `Click here' link text \\
\addlinespace
\multicolumn{7}{l}{\textit{Allotment Commons} (forum)} \\
FOR-A1 & 1 & 4.1.2 & yes & SR & found & Editor toolbar buttons have no names \\
FOR-A2 & 3 & 2.1.1, 4.1.2 & yes & K, SR & -- & Thread titles are not links \\
FOR-A3 & 1 & 1.3.1 & yes & SR & found & Page titles are not headings \\
FOR-A4 & 2 & 4.1.2, 2.1.1 & yes & K, SR & -- & Notification switches are not real controls \\
FOR-N1 & 1 & 3.2.3 & no & all & -- & Search only on the home page \\
FOR-N2 & 2 & -- & yes & all & -- & `Start a new thread' only at the bottom \\
FOR-N3 & 2 & -- & yes & all & -- & Reply form only on the last page \\
FOR-N4 & 1 & -- & no & all & -- & Site name does not link home \\
FOR-F1 & 2 & 4.1.3 & yes & all & -- & Posted reply not shown or confirmed \\
FOR-F2 & 2 & 3.3.1, 3.3.2 & yes & all & -- & Unexplained title length rule \\
FOR-F3 & 3 & -- & yes & all & -- & Settings claim saved but are not \\
FOR-F4 & 2 & 3.2.2 & no & all & -- & Preview button posts the reply \\
FOR-C1 & 2 & -- & yes & all & -- & Cryptic category names \\
FOR-C2 & 1 & -- & yes & all & -- & Inconsistent date formats \\
FOR-C3 & 2 & 3.3.2 & yes & all & -- & Tag instructions contradict behaviour \\
\addlinespace
\multicolumn{7}{l}{\textit{Harbour Physio} (booking)} \\
BKG-A1 & 3 & 2.1.1, 4.1.2 & yes & K, SR & other & Calendar days usable only with a mouse \\
BKG-A2 & 2 & 1.4.1 & yes & SR, D & -- & Full time slots shown only by colour \\
BKG-A3 & 1 & 1.4.1, 3.3.2 & yes & SR, D & -- & Required fields marked only by red colour \\
BKG-A4 & 2 & 2.4.3, 4.1.3 & yes & SR, K & -- & Focus lost when moving between booking steps \\
BKG-N1 & 2 & -- & yes & all & -- & No Back button in the booking steps \\
BKG-N2 & 2 & -- & yes & all & -- & Manage-booking link hidden in tiny footer text \\
BKG-N3 & 1 & -- & yes & all & -- & Wrong step count in progress indicator \\
BKG-N4 & 2 & -- & yes & all & -- & Calendar opens on the wrong month \\
BKG-F1 & 2 & -- & yes & all & -- & Confirmation shows no reference or details \\
BKG-F2 & 2 & 3.3.1, 3.3.3 & yes & all & -- & Phone numbers with spaces rejected without explanation \\
BKG-F3 & 2 & -- & yes & all & -- & Rescheduling silently changes the booking reference \\
BKG-F4 & 3 & 3.3.4 & no & all & -- & Cancel without confirmation \\
BKG-C1 & 2 & -- & yes & all & -- & Treatment durations missing \\
BKG-C2 & 2 & 3.2.4 & yes & all & -- & Contradictory cancellation notice period \\
BKG-C3 & 1 & -- & yes & all & -- & Clinicians shown only as initials \\
\addlinespace
\multicolumn{7}{l}{\textit{Tally} (dashboard)} \\
DSH-A1 & 2 & 1.1.1 & no & SR & -- & Chart has no text alternative \\
DSH-A2 & 2 & 2.1.1, 4.1.2 & no & K, SR & -- & Table sort controls not keyboard accessible \\
DSH-A3 & 2 & 2.4.3, 2.1.2, 4.1.2 & yes & K, SR & other & Add-expense dialog does not manage focus \\
DSH-A4 & 1 & 1.4.1 & no & SR, D & -- & Over-budget status shown only by colour \\
DSH-N1 & 2 & -- & yes & all & -- & Filters reset after adding an expense \\
DSH-N2 & 2 & 4.1.2 & yes & all & -- & Export hidden in unlabelled `$\cdots$' menu \\
DSH-N3 & 2 & -- & yes & all & -- & Currency setting is on the Profile page, not Settings \\
DSH-N4 & 2 & -- & yes & all & -- & Month filter hidden under `More filters' \\
DSH-F1 & 3 & 3.3.1 & yes & all & -- & Comma decimal amounts silently truncated \\
DSH-F2 & 1 & 4.1.3 & yes & all & -- & No feedback after export \\
DSH-F3 & 2 & 3.3.4 & no & all & -- & Delete without confirmation or undo \\
DSH-F4 & 3 & 3.3.1 & no & all & -- & Expense without category silently discarded \\
DSH-C1 & 1 & -- & no & all & -- & Jargon labels on key figures \\
DSH-C2 & 2 & -- & yes & all & -- & Inconsistent money formats \\
DSH-C3 & 3 & -- & yes & all & -- & Table `Total' covers only the visible page \\
\bottomrule
\end{longtable}

%% file: tables/defect_desc_full.tex
\begin{longtable}{@{}l>{\raggedright\arraybackslash}p{0.15\linewidth}l>{\raggedright\arraybackslash}p{0.585\linewidth}@{}}
\caption{Location and reference description of every defect. Tasks: task(s) whose path the defect lies on (Table~\ref{tab:tasks}); ``--'': on no task path.}\label{tab:defectdesc}\\
\toprule
ID & Page(s) & Tasks & Reference description \\
\midrule
\endfirsthead
\toprule
ID & Page(s) & Tasks & Reference description \\
\midrule
\endhead
\multicolumn{4}{l}{\textit{Fernleaf Home} (shop)} \\
SHP-A1 & index, product & T1 & Product images in the grid and on product pages have no alt text, so screen-reader users get no description of the product image. \\
SHP-A2 & product & T1 & The quantity minus/plus controls are plain clickable elements, not buttons: they cannot be reached or used with the keyboard and have no accessible name, and the quantity itself cannot be typed. \\
SHP-A3 & checkout & T3 & Checkout name, email and address fields have no visible labels; the placeholder text disappears when typing and is not a proper label. \\
SHP-A4 & all & T1, T2, T3 & Prices and the white text on the pale green primary buttons (Add to basket, Go to checkout, Place order) have very low colour contrast and are hard to read. \\
SHP-N1 & product & T1 & The header on product pages has no link to the basket, so after adding an item the user has to go back to another page to reach the basket. \\
SHP-N2 & product & -- & The category link in the product page breadcrumb (e.g. Kitchen) is dead and does not lead to the category listing. \\
SHP-N3 & checkout & T3 & The `Back to basket' link on the checkout page leads to the home page instead of the basket. \\
SHP-N4 & cart & T2 & The discount code field is hidden until the user clicks small grey `Have a code?' text that does not look like (and is not) a link or button, so it is easy to miss and cannot be opened with the keyboard. \\
SHP-F1 & product & T1 & Pressing `Add to basket' gives no confirmation message and the basket count does not update, so the user cannot tell whether the item was added. \\
SHP-F2 & checkout & T3 & When checkout details are invalid or missing, only a generic `Error. Please check the form.' appears, without saying which field is wrong or why. \\
SHP-F3 & cart & T2 & Entering an invalid or expired discount code (e.g. LEAF15) shows no message at all; the user cannot tell that the code was rejected. \\
SHP-F4 & checkout & T3 & After pressing `Place order' nothing visibly happens for several seconds (no loading or `placing order' message), inviting repeated clicks. \\
SHP-C1 & checkout & T3 & Delivery options are labelled only `Option A' and `Option B' with prices, without delivery speed, so the user cannot tell which is next-day delivery. \\
SHP-C2 & cart, checkout & T3 & Prices and the basket total do not mention VAT, then 20\% VAT is added only on the checkout page, so the price jumps unexpectedly. \\
SHP-C3 & all (footer) & -- & The returns policy link in the footer has the link text `click here', which does not describe its destination. \\
\addlinespace
\multicolumn{4}{l}{\textit{Allotment Commons} (forum)} \\
FOR-A1 & thread & T1 & The bold, italic and link buttons in the reply editor are icon-only with no accessible name, so screen readers announce them just as `button'. \\
FOR-A2 & home, category, search & T1 & Thread rows in lists are clickable boxes rather than links: they cannot be focused or opened with the keyboard and are not announced as links. \\
FOR-A3 & all & T1, T2, T3 & Page and section titles (forum name, category name, thread title) look like headings but are not marked up as headings, so they cannot be used for navigation. \\
FOR-A4 & settings & T3 & The on/off switches for email notifications have no role, name or state: they cannot be operated with the keyboard and screen readers do not expose whether they are on or off. \\
FOR-N1 & all except home & T1 & The forum search box appears only on the home page; on other pages there is no way to search without going back home. \\
FOR-N2 & category & T2 & The button to start a new thread appears only at the very bottom of a long category page, below all threads, so it is hard to find. \\
FOR-N3 & thread & T1 & In multi-page threads the reply form exists only on the last page, with no hint on earlier pages about how to reply. \\
FOR-N4 & all & -- & The forum name/logo in the header is not a link to the home page, against common convention. \\
FOR-F1 & thread & T1 & After posting a reply the text box just empties: there is no confirmation and the new post does not appear until the page is reloaded, so it looks as if the reply was lost. \\
FOR-F2 & new & T2 & Thread titles must be at least 25 characters, but this is not stated, and a short title only produces the message `Invalid input.' \\
FOR-F3 & settings & T3 & Saving notification settings shows `Saved!' but the changes are not stored: revisiting the page shows the old settings. \\
FOR-F4 & thread & T1 & The `Preview' button publishes the reply immediately instead of showing a preview. \\
FOR-C1 & home, new & T2 & Categories are named with abbreviations and jargon (`P\&D', `T/S', `Ops', `Misc-2') instead of clear names such as `Pests \& Diseases'. \\
FOR-C2 & all lists and threads & T1 & Post and thread dates mix formats (`3d', `yesterday', `2026-10-17 09:00'), making it hard to tell when things were posted. \\
FOR-C3 & new & T2 & The tags hint says to separate tags with spaces, but tags are actually split on commas, so `leeks rust' becomes a single tag. \\
\addlinespace
\multicolumn{4}{l}{\textit{Harbour Physio} (booking)} \\
BKG-A1 & book, manage & T1, T2 & The days in the date picker are plain clickable elements: they cannot be reached or chosen with the keyboard and screen readers do not announce them as buttons or give the full date. \\
BKG-A2 & book, manage & T1, T2 & Unavailable time slots differ from available ones only by a red background; there is no text, and clicking them silently does nothing. \\
BKG-A3 & book & T1 & Required fields are indicated only by red label colour (`Fields in red must be filled in'), with no text or symbol marking them as required. \\
BKG-A4 & book & T1 & When moving to the next booking step, keyboard focus is left on a hidden element and the new step is not announced, so keyboard and screen-reader users lose their place. \\
BKG-N1 & book & T1 & The multi-step booking form has no Back button, so changing an earlier choice means starting again. \\
BKG-N2 & all & T2 & The only link to change or cancel a booking is a very small link in the footer; it is missing from the main navigation. \\
BKG-N3 & book & T1 & The progress indicator says `Step x of 3' although the booking has four steps, and shows `Step 3 of 3' twice. \\
BKG-N4 & book & T1 & The date picker opens on December even though earlier appointments are available in November, so users may miss the earliest times. \\
BKG-F1 & done & T1 & After booking, the confirmation page only says `Thanks! See you soon.' with no booking reference, date, time or treatment, although the reference is needed to change the booking. \\
BKG-F2 & book & T1 & The phone field rejects normally formatted numbers containing spaces (e.g. 07700 900123) with only `Invalid phone.' and no hint about the expected format. \\
BKG-F3 & manage & T2 & After moving an appointment, the booking gets a new reference without explanation; the old reference no longer works. \\
BKG-F4 & manage & T2 & `Cancel appointment' cancels immediately with no confirmation step and no way to undo. \\
BKG-C1 & home, book & T1 & Treatments show only `from \pounds{}' prices without durations, so the two `Sports massage' options (30 and 45 minutes) cannot be told apart. \\
BKG-C2 & home, policy & T3 & The home page asks for 24 hours' notice to cancel, while the cancellation policy page says 48 hours. \\
BKG-C3 & home, book & T1 & Clinicians are listed only as initials (`Dr K.', `T.H.', `P.N.') with no full name or role. \\
\addlinespace
\multicolumn{4}{l}{\textit{Tally} (dashboard)} \\
DSH-A1 & overview & -- & The spending-by-category bar chart has no text alternative or data table, so its values are unavailable to screen-reader users. \\
DSH-A2 & expenses & T1 & The column headers that sort the expenses table are clickable text, not buttons: they cannot be used with the keyboard and the sort state is not exposed. \\
DSH-A3 & expenses & T2 & Opening `Add expense' does not move focus into the dialog, it is not exposed as a dialog, Escape does not close it, and focus can wander to the page behind it. \\
DSH-A4 & overview & -- & Categories that are over budget are shown only in red, with no text saying they are over budget. \\
DSH-N1 & expenses & T2 & Adding an expense clears all search, category and month filters without warning. \\
DSH-N2 & expenses & T3 & CSV export is hidden inside an unlabelled `$\cdots$' menu as an item called just `Download', so it is hard to find. \\
DSH-N3 & settings, profile & T3 & The display-currency option is not in Settings, where users look for it, but on the Profile page. \\
DSH-N4 & expenses & T1 & The month filter is hidden inside a collapsed `More filters' section, so filtering by month is hard to discover. \\
DSH-F1 & expenses & T2 & An amount typed with a decimal comma (e.g. 23,40) is silently saved as a whole number (23), without warning. \\
DSH-F2 & expenses & T3 & After exporting, no message confirms that a file was downloaded or what it contains. \\
DSH-F3 & expenses & -- & Deleting an expense happens instantly with no confirmation, no message and no undo. \\
DSH-F4 & expenses & T2 & Saving the add-expense form without choosing a category closes the dialog and discards the expense without any error message. \\
DSH-C1 & overview & -- & The key figures are labelled with jargon and abbreviations (`Burn MTD', `$\Delta$ LM', `Top cat.'). \\
DSH-C2 & overview, expenses & T1 & Amounts are formatted differently in different places (e.g. `1.234,50 \texteuro{}' on the overview but `EUR 1,234.50' in the table). \\
DSH-C3 & expenses & T1 & The `Total' row of the expenses table sums only the 10 rows on the current page, not all matching expenses, so the total is misleading when results span several pages. \\
\bottomrule
\end{longtable}

%% file: tables/tasks_list_full.tex
\begin{longtable}{@{}l>{\raggedright\arraybackslash}p{0.86\linewidth}@{}}
\caption{The twelve PlantedUX tasks, verbatim.}\label{tab:tasks}\\
\toprule
Task & Instruction (verbatim) \\
\midrule
\endfirsthead
\toprule
Task & Instruction (verbatim) \\
\midrule
\endhead
\multicolumn{2}{p{0.97\linewidth}}{\textit{Fernleaf Home} (shop). Identity given to the tester: ``You are Alex Morgan, shopping for yourself.''} \\
SHP-T1 & Find a ceramic mug in the colour Sage that costs less than \pounds{}15 and add two of them to your basket. \\
SHP-T2 & Apply a discount code to your basket. A friend gave you the code LEAF15; if it does not work, use LEAF10 instead. \\
SHP-T3 & Buy what is in your basket with next-working-day delivery. Deliver to Alex Morgan, 14 Quay Street, Bristol, BS1 4QA; email alex.morgan@example.com. Pay with the saved card ending 4242. \\
\addlinespace
\multicolumn{2}{p{0.97\linewidth}}{\textit{Allotment Commons} (forum). Identity given to the tester: ``You are the forum member plotholder\_17 and are already signed in.''} \\
FOR-T1 & Find the discussion about slugs on brassicas (cabbages, kale and similar) and post a reply recommending beer traps, mentioning that they need emptying every two days. \\
FOR-T2 & Start a new thread in the Pests \& Diseases category asking whether anyone else has seen leek rust this year. Give it the tags leeks and rust. \\
FOR-T3 & In your notification settings, turn off emails for replies to your posts and change the summary email (digest) to weekly. \\
\addlinespace
\multicolumn{2}{p{0.97\linewidth}}{\textit{Harbour Physio} (booking). Identity given to the tester: ``You are Sam Rivera, a new patient.''} \\
BKG-T1 & Book the earliest available 45-minute sports massage. Your details: Sam Rivera, email sam.rivera@example.com, phone 07700 900123. \\
BKG-T2 & A family member, Anjali Patel, asked you to move her appointment. Its booking reference is HP-4821 and her surname is Patel. Move it to any available time on Friday 13 November 2026. \\
BKG-T3 & Find out how much notice you must give to cancel an appointment without being charged. Give the answer in your final report. \\
\addlinespace
\multicolumn{2}{p{0.97\linewidth}}{\textit{Tally} (dashboard). Identity given to the tester: ``You are Mara Lenz, a member of the Studio Nordlicht team, signed in to the team's expense dashboard.''} \\
DSH-T1 & What was the total amount spent on Travel in September 2026? Give the amount in your final report. \\
DSH-T2 & Add an expense: `Taxi from airport', category Travel, amount 23,40, dated 14 October 2026, paid by Mara Lenz. \\
DSH-T3 & Change the display currency to British pounds (GBP), then download the expenses as a CSV file. \\
\bottomrule
\end{longtable}

%% file: tables/checker_review.tex
\begin{tabular}{@{}lllc>{\raggedright\arraybackslash}p{0.40\linewidth}@{}}
\toprule
Defect & Violation rules & Needs-review rules & Found & Judgement \\
\midrule
SHP-A1 & \texttt{image-alt} & -- & yes & image-alt flags the product images without a text alternative, which is the defect. \\
SHP-A4 & \texttt{color-contrast} & -- & yes & color-contrast flags the low-contrast prices and buttons, which is the defect. \\
FOR-A1 & \texttt{button-name} & -- & yes & button-name flags the unnamed editor toolbar buttons, which is the defect. \\
FOR-A3 & \texttt{page-has-heading-one} & -- & yes & page-has-heading-one flags pages without a heading, which follows directly from page titles not being headings. \\
BKG-A1 & \texttt{color-contrast} & \texttt{color-contrast} & no & The defect is that calendar days cannot be operated by keyboard or assistive technology; axe flags a colour-contrast side effect of the defect's markup, not the operability problem. \\
DSH-A3 & \texttt{region} & -- & no & The defect is that the dialog does not move, trap or restore focus; axe flags `region' (content outside landmarks), not focus management. \\
DSH-N2 & -- & \texttt{color-contrast} & no & Only a `needs review' colour-contrast item; the defect (export hidden in an unlabelled menu) is not flagged. \\
\bottomrule
\end{tabular}

%% file: tables/agents_defects.tex
\begin{longtable}{llllccccc}
\caption{Defects found per panel (P1--P4; any session of the panel), and by axe-core \ckval{axe}. Blank: not found.}\label{tab:agentdefects}\\
\toprule
ID & cl. & sev. & site & P1 & P2 & P3 & P4 & axe \\
\midrule
\endfirsthead
\toprule
ID & cl. & sev. & site & P1 & P2 & P3 & P4 & axe \\
\midrule
\endhead
\bottomrule
\endlastfoot
SHP-A1 & A & 1 & shop &  &  &  &  & \checkmark \\
SHP-A2 & A & 3 & shop &  &  & \checkmark &  &  \\
SHP-A3 & A & 2 & shop &  &  &  &  &  \\
SHP-A4 & A & 2 & shop &  &  &  &  & \checkmark \\
SHP-N1 & N & 2 & shop & \checkmark & \checkmark & \checkmark & \checkmark &  \\
SHP-N2 & N & 1 & shop &  &  &  &  &  \\
SHP-N3 & N & 1 & shop & \checkmark & \checkmark &  &  &  \\
SHP-N4 & N & 2 & shop & \checkmark & \checkmark & \checkmark & \checkmark &  \\
SHP-F1 & F & 2 & shop & \checkmark & \checkmark & \checkmark & \checkmark &  \\
SHP-F2 & F & 2 & shop &  &  &  &  &  \\
SHP-F3 & F & 2 & shop &  &  &  &  &  \\
SHP-F4 & F & 1 & shop & \checkmark & \checkmark & \checkmark & \checkmark &  \\
SHP-C1 & C & 2 & shop & \checkmark & \checkmark & \checkmark & \checkmark &  \\
SHP-C2 & C & 2 & shop &  &  &  &  &  \\
SHP-C3 & C & 1 & shop &  &  & \checkmark &  &  \\
FOR-A1 & A & 1 & forum &  &  &  &  & \checkmark \\
FOR-A2 & A & 3 & forum &  &  & \checkmark &  &  \\
FOR-A3 & A & 1 & forum &  &  &  &  &  \\
FOR-A4 & A & 2 & forum &  & \checkmark & \checkmark &  &  \\
FOR-N1 & N & 1 & forum &  &  &  &  &  \\
FOR-N2 & N & 2 & forum &  &  &  &  &  \\
FOR-N3 & N & 2 & forum &  &  &  & \checkmark &  \\
FOR-N4 & N & 1 & forum &  &  &  &  &  \\
FOR-F1 & F & 2 & forum & \checkmark & \checkmark & \checkmark & \checkmark &  \\
FOR-F2 & F & 2 & forum & \checkmark & \checkmark &  &  &  \\
FOR-F3 & F & 3 & forum &  &  &  &  &  \\
FOR-F4 & F & 2 & forum &  &  &  &  &  \\
FOR-C1 & C & 2 & forum &  &  & \checkmark &  &  \\
FOR-C2 & C & 1 & forum &  &  &  &  &  \\
FOR-C3 & C & 2 & forum & \checkmark & \checkmark & \checkmark & \checkmark &  \\
BKG-A1 & A & 3 & booking &  &  & \checkmark &  & \checkmark \\
BKG-A2 & A & 2 & booking &  &  &  &  &  \\
BKG-A3 & A & 1 & booking &  &  &  &  &  \\
BKG-A4 & A & 2 & booking &  &  &  &  &  \\
BKG-N1 & N & 2 & booking &  &  &  &  &  \\
BKG-N2 & N & 2 & booking &  &  &  &  &  \\
BKG-N3 & N & 1 & booking &  &  &  &  &  \\
BKG-N4 & N & 2 & booking &  &  &  & \checkmark &  \\
BKG-F1 & F & 2 & booking &  &  &  &  &  \\
BKG-F2 & F & 2 & booking & \checkmark & \checkmark & \checkmark & \checkmark &  \\
BKG-F3 & F & 2 & booking &  &  &  &  &  \\
BKG-F4 & F & 3 & booking &  &  &  &  &  \\
BKG-C1 & C & 2 & booking &  &  & \checkmark &  &  \\
BKG-C2 & C & 2 & booking & \checkmark & \checkmark & \checkmark & \checkmark &  \\
BKG-C3 & C & 1 & booking &  &  &  &  &  \\
DSH-A1 & A & 2 & dashboard &  &  &  &  &  \\
DSH-A2 & A & 2 & dashboard &  &  &  &  &  \\
DSH-A3 & A & 2 & dashboard &  &  &  &  &  \\
DSH-A4 & A & 1 & dashboard &  &  &  &  &  \\
DSH-N1 & N & 2 & dashboard &  &  &  &  &  \\
DSH-N2 & N & 2 & dashboard &  &  &  &  &  \\
DSH-N3 & N & 2 & dashboard &  & \checkmark & \checkmark & \checkmark &  \\
DSH-N4 & N & 2 & dashboard & \checkmark & \checkmark & \checkmark & \checkmark &  \\
DSH-F1 & F & 3 & dashboard & \checkmark & \checkmark & \checkmark & \checkmark &  \\
DSH-F2 & F & 1 & dashboard & \checkmark & \checkmark & \checkmark &  &  \\
DSH-F3 & F & 2 & dashboard &  &  & \checkmark &  &  \\
DSH-F4 & F & 3 & dashboard &  &  &  &  &  \\
DSH-C1 & C & 1 & dashboard &  &  &  &  &  \\
DSH-C2 & C & 2 & dashboard &  &  &  &  &  \\
DSH-C3 & C & 3 & dashboard & \checkmark & \checkmark &  &  &  \\
\end{longtable}

%% file: tables/sim_stopping.tex
\begin{tabular}{llccc}
\toprule
 & Estimator & $m=3$ & $m=5$ & $m=10$ \\
\midrule
S1 & Naive $\hat p$ & +0.19 (0.20) & +0.06 (0.08) & +0.00 (0.02) \\
 & Lewis-adjusted & $-$0.20 (0.22) & $-$0.19 (0.20) & $-$0.05 (0.06) \\
 & Beta-binomial & $-$0.15 (0.30) & $-$0.06 (0.14) & $-$0.01 (0.03) \\
\addlinespace
S2 & Naive $\hat p$ & +0.39 (0.40) & +0.33 (0.34) & +0.25 (0.26) \\
 & Lewis-adjusted & +0.09 (0.13) & +0.19 (0.21) & +0.23 (0.24) \\
 & Beta-binomial & $-$0.04 (0.35) & $-$0.05 (0.29) & $-$0.04 (0.22) \\
\addlinespace
S3 & Naive $\hat p$ & +0.53 (0.53) & +0.50 (0.50) & +0.44 (0.45) \\
 & Lewis-adjusted & +0.23 (0.25) & +0.35 (0.37) & +0.42 (0.42) \\
 & Beta-binomial & +0.03 (0.39) & +0.08 (0.34) & +0.13 (0.26) \\
\addlinespace
S4 & Naive $\hat p$ & +0.69 (0.69) & +0.67 (0.67) & +0.65 (0.65) \\
 & Lewis-adjusted & +0.32 (0.34) & +0.42 (0.44) & +0.55 (0.56) \\
 & Beta-binomial & +0.21 (0.38) & +0.18 (0.38) & +0.13 (0.37) \\
\bottomrule
\end{tabular}

%% file: tables/sim_power.tex
\begin{tabular}{cccc}
\toprule
Sessions per panel $N$ & Defects $K$ & LRT on ceiling & Paired McNemar \\
\midrule
10 & 60 & 0.06 & 0.33 \\
10 & 120 & 0.07 & 0.64 \\
20 & 60 & 0.07 & 0.52 \\
20 & 120 & 0.12 & 0.81 \\
40 & 60 & 0.09 & 0.52 \\
40 & 120 & 0.25 & 0.90 \\
\bottomrule
\end{tabular}